\documentclass[conference]{IEEEtran}

\usepackage{silence}
\ifCLASSOPTIONcompsoc
  \usepackage[nocompress]{cite}
\else
  \usepackage{cite}
\fi

\PassOptionsToPackage{hyphens}{url}
\usepackage[T1]{fontenc}
\usepackage[utf8]{inputenc}
\usepackage{pslatex}

\usepackage{amsthm}
\newtheorem*{definition}{Definition}
\usepackage{amsmath}
\usepackage{amssymb}
\usepackage{amsfonts}
\usepackage{mathtools}

\usepackage{algorithm}
\usepackage{algpseudocode}
\usepackage{graphicx}
\usepackage{textcomp}
\usepackage{bmpsize}
\usepackage{xcolor}

\usepackage{pifont}
\usepackage{fontawesome}
\usepackage{booktabs}
\usepackage{tabularx}
\usepackage{threeparttable}
\usepackage{multirow}
\usepackage{makecell}
\usepackage[acronym]{glossaries}
\glsdisablehyper
\usepackage{orcidlink}

\usepackage{tikz}
\usetikzlibrary{positioning}
\usepackage{adjustbox}
\usepackage{array}
\usepackage{xspace}
\usepackage{capt-of}

\usepackage{hyperref}
\usepackage[capitalise,nameinlink]{cleveref}
\usepackage{pdflscape}
\usepackage{url}

\usepackage[kerning,spacing]{microtype}
\microtypecontext{spacing=nonfrench}

\usepackage{numspell}
\usepackage{nth}
\usepackage{siunitx}
\newcolumntype{R}[2]{%
    >{\adjustbox{angle=#1,lap=\width-(#2)}\bgroup}%
    l%
    <{\egroup}%
}
\newcommand{\norm}[1]{\left\lVert#1\right\rVert}

\newcommand{\secp}[1]{\texttt{secp#1}}

\newcommand{\putty}{PuTTY\xspace}

\newcommand{\flatter}{\texttt{flatter}\xspace}

\renewcommand{\paragraph}[1]{\subsubsection*{#1}}

\ExplSyntaxOn
\NewDocumentCommand{\calc}{om}{
  \tl_set:Nx \l_tmpa_tl {#2}
  \tl_remove_all:Nn \l_tmpa_tl {,}
  \IfNoValueTF{#1}{\num{\fp_eval:n{\l_tmpa_tl}}}{\num[#1]{\fp_eval:n{\l_tmpa_tl}}}
}
\ExplSyntaxOff
\newacronym{ECDSA}{ECDSA}{Elliptic Curve Digital Signature Algorithm}
\newacronym{EdDSA}{EdDSA}{Edwards-curve Digital Signature Algorithm}
\newacronym{HNP}{HNP}{Hidden Number Problem}
\newacronym{EHNP}{EHNP}{Extended Hidden Number Problem}
\newacronym{HNP2H}{HNP-2H}{HNP With Two Holes}
\newacronym{LDAP}{LDAP}{Lightweight Directory Access Protocol}
\newacronym{MSB}{MSB}{most significant bit}
\newacronym{LSB}{LSB}{least significant bit}
\newacronym{AS}{AS}{Autonomous System}
\newacronym{CVP}{CVP}{Closest Vector Problem}
\newacronym{SVP}{SVP}{Shortest Vector Problem}
\newacronym{uSVP}{uSVP}{Unique Shortest Vector Problem}
\newacronym{APK}{APK}{Android Package}
\newacronym{APT}{APT}{Advanced Packaging Tool}
\newacronym{TLS}{TLS}{Transport Layer Security}
\newacronym{SSH}{SSH}{Secure Shell}
\newacronym{DNSSEC}{DNSSEC}{Domain Name System Security Extensions}
\newacronym{PyPI}{PyPI}{Python Package Index}
\newacronym{ZSK}{ZSK}{Zone Signing Key}
\newacronym{CI}{CI}{Continuous Integration}

\newcommand{\totalrecovered}{410,566}
\newcommand{\ecdsarecovered}{4,880}
\newcommand{\schnorrrecovered}{678}
\newcommand{\eddsarecovered}{405,008}
\newcommand{\hnprecovered}{1,290}
\newcommand{\reuserecovered}{401,608}
\newcommand{\intrakeyreuserecovered}{1,932}
\newcommand{\crosskeyreuserecovered}{400,191}
\newcommand{\singlesigrecovered}{9,243}
\newcommand{\knownnoncerecovered}{9,100}
\newcommand{\keqdrecovered}{4}
\newcommand{\keqhrecovered}{9,096}

\newcommand{\smallnoncerecovered}{143}
\newcommand{\ehnprecovered}{135}
\newcommand{\windowsrecovered}{12}
\newcommand{\zeroprefixrecovered}{454}
\newcommand{\zerosuffixrecovered}{684}
\newcommand{\commonprefixrecovered}{12}
\newcommand{\commonsuffixrecovered}{5}
\newcommand{\zerooffsetrecovered}{135}
\newcommand{\commonoffsetrecovered}{0}

\newcommand{\totalkeys}{2,037,900,739}

\newcommand{\totaltwosigkeys}{377,766,188}

\newcommand{\totalsigs}{10,696,664,061}
\newcommand{\totalecdsasigs}{9,468,123,103}

\newcommand{\totaledwardsTwoFiveFivesigs}{918,677,172}

\newcommand{\numsources}{7}
\newcommand{\numcurves}{6}

\newcommand{\crosssourcekeys}{571,544}
\newcommand{\crosssourcebroken}{95}
\newcommand{\bitcoinethmainnetcrosssourcekeys}{570,506}

\newcommand{\sixbitneededsigs}{52}

\newcommand{\totalcpuyears}{17.21}

\newcommand{\totalfundsusd}{6,581,570}

\newcommand{\bitcoinschnorrfunds}{102.83023612}
\newcommand{\bitcoinschnorrfundsusd}{6,463,174}

\newcommand{\smallnonceonly}{103}

\newcommand{\secpKOneminbias}{6}

\newcommand{\secpRThreeEightFourminbias}{8}
\newcommand{\secpRFiveTwoOneminbias}{12}

\newcommand{\bitcointotalkeys}{1,589,791,387}

\newcommand{\bitcointotalkeysecdsa}{1,523,713,089}
\newcommand{\bitcointotalsigsecdsa}{3,468,467,080}
\newcommand{\bitcointotaltwosigkeysecdsa}{137,085,925}
\newcommand{\bitcointotalkeysschnorr}{66,078,298}
\newcommand{\bitcointotalsigsschnorr}{309,833,358}
\newcommand{\bitcointotaltwosigkeysschnorr}{4,503,113}

\newcommand{\bitcoincpuyears}{8.33}

\newcommand{\bitcoinecdsabrokenkeysreuse}{1,379}

\newcommand{\bitcoinecdsabrokenkeysxkey}{2,043}

\newcommand{\bitcoinecdsabrokenkeyssinglesig}{101}

\newcommand{\bitcoinecdsabrokenkeysehnp}{135}

\newcommand{\bitcoinecdsabrokenkeyszeroprefix}{361}

\newcommand{\bitcoinecdsabrokenkeyszerosuffix}{6}

\newcommand{\bitcoinecdsabrokenkeyscommonprefix}{6}

\newcommand{\bitcoinecdsabrokenkeyscommonsuffix}{2}

\newcommand{\bitcoinecdsabrokenkeyszerooffset}{135}

\newcommand{\bitcoinecdsabrokenkeyscommonoffset}{0}

\newcommand{\bitcoinschnorrbrokenkeyshnp}{678}
\newcommand{\bitcoinschnorrbadsigshnp}{202,103}
\newcommand{\bitcoinschnorrbrokenkeysreuse}{0}

\newcommand{\bitcoinschnorrbrokenkeysxkey}{0}

\newcommand{\bitcoinschnorrbrokenkeyssinglesig}{0}

\newcommand{\bitcoinschnorrbrokenkeyswindow}{12}

\newcommand{\bitcoinschnorrbrokenkeyszeroprefix}{0}

\newcommand{\bitcoinschnorrbrokenkeyszerosuffix}{678}

\newcommand{\bitcoinschnorrbrokenkeyscommonprefix}{0}

\newcommand{\bitcoinschnorrbrokenkeyscommonsuffix}{0}

\newcommand{\bitcoinschnorrbrokenkeyszerooffset}{0}

\newcommand{\bitcoinschnorrbrokenkeyscommonoffset}{0}

\newcommand{\cardanototalkeys}{52,888,593}
\newcommand{\cardanototalsigs}{203,402,493}

\newcommand{\cardanototalkeyseddsa}{52,888,593}
\newcommand{\cardanototalsigseddsa}{203,402,493}
\newcommand{\cardanototaltwosigkeyseddsa}{11,554,638}

\newcommand{\cardanoxkeytotal}{468,017}

\newcommand{\cardanoxkeyclusters}{8,555}

\newcommand{\cardanobrokenkeysreuse}{1}

\newcommand{\cardanobrokenkeysxkey}{394,567}

\newcommand{\cardanobrokenkeyssinglesig}{9,095}

\newcommand{\cardanobrokenkeyskeqh}{9,095}
\newcommand{\cardanobadsigskeqh}{175,211}

\newcommand{\cardanobrokenkeyszeroprefix}{0}

\newcommand{\cardanobrokenkeyszerosuffix}{0}

\newcommand{\cardanobrokenkeyscommonprefix}{0}

\newcommand{\cardanobrokenkeyscommonsuffix}{0}

\newcommand{\cardanobrokenkeyszerooffset}{0}

\newcommand{\cardanobrokenkeyscommonoffset}{0}

\newcommand{\dnssectotalkeys}{11,629,137}
\newcommand{\dnssectotalsigs}{1,450,857,745}

\newcommand{\dnssectotalkeysecdsa}{11,218,621}
\newcommand{\dnssectotalsigsecdsa}{1,435,907,136}
\newcommand{\dnssectotaltwosigkeysecdsa}{10,901,226}
\newcommand{\dnssectotalkeyseddsa}{410,516}
\newcommand{\dnssectotalsigseddsa}{14,950,609}
\newcommand{\dnssectotaltwosigkeyseddsa}{407,414}

\newcommand{\dnssecbrokenkeys}{707}

\newcommand{\dnssecxkeytotal}{762}
\newcommand{\dnssecxkeybroken}{707}

\newcommand{\dnssecxkeyclusters}{36}

\newcommand{\dnssececdsabrokenkeysreuse}{470}

\newcommand{\dnssececdsabrokenkeysxkey}{651}

\newcommand{\dnssececdsabrokenkeyssinglesig}{2}

\newcommand{\dnssececdsabrokenkeyszeroprefix}{0}

\newcommand{\dnssececdsabrokenkeyszerosuffix}{0}

\newcommand{\dnssececdsabrokenkeyscommonprefix}{0}

\newcommand{\dnssececdsabrokenkeyscommonsuffix}{0}

\newcommand{\dnsseceddsabrokenkeysreuse}{0}

\newcommand{\dnsseceddsabrokenkeysxkey}{0}

\newcommand{\dnsseceddsabrokenkeyssinglesig}{0}

\newcommand{\dnsseceddsabrokenkeyszeroprefix}{0}

\newcommand{\dnsseceddsabrokenkeyszerosuffix}{0}

\newcommand{\dnsseceddsabrokenkeyscommonprefix}{0}

\newcommand{\dnsseceddsabrokenkeyscommonsuffix}{0}

\newcommand{\ethmainnettotalkeys}{317,205,352}
\newcommand{\ethmainnettotalsigs}{3,672,374,031}

\newcommand{\ethmainnettotalkeysecdsa}{317,205,352}
\newcommand{\ethmainnettotalsigsecdsa}{3,672,374,031}
\newcommand{\ethmainnettotaltwosigkeysecdsa}{180,434,615}

\newcommand{\ethmainnetcpuyears}{4.17}

\newcommand{\ethmainnetbrokenkeysreuse}{83}

\newcommand{\ethmainnetbrokenkeysxkey}{54}

\newcommand{\ethmainnetbrokenkeyssinglesig}{44}

\newcommand{\ethmainnetbrokenkeyszeroprefix}{89}

\newcommand{\ethmainnetbrokenkeyszerosuffix}{0}

\newcommand{\ethmainnetbrokenkeyscommonprefix}{6}

\newcommand{\ethmainnetbrokenkeyscommonsuffix}{0}

\newcommand{\ethmainnetbrokenkeyszerooffset}{0}

\newcommand{\ethmainnetbrokenkeyscommonoffset}{0}

\newcommand{\solanatotalkeys}{43,348,555}
\newcommand{\solanatotalsigs}{700,354,498}

\newcommand{\solanasignatures}{700,354,498}
\newcommand{\solanatotalkeyseddsa}{43,348,555}
\newcommand{\solanatotalsigseddsa}{700,354,498}
\newcommand{\solanatotaltwosigkeyseddsa}{10,306,235}

\newcommand{\solanaxkeytotal}{3,330}
\newcommand{\solanaxkeybroken}{2,876}

\newcommand{\solanaxkeyclusters}{217}

\newcommand{\solanabrokenkeysreuse}{0}

\newcommand{\solanabrokenkeysxkey}{2,876}

\newcommand{\solanabrokenkeyssinglesig}{0}

\newcommand{\solanabrokenkeyszeroprefix}{0}

\newcommand{\solanabrokenkeyszerosuffix}{0}

\newcommand{\solanabrokenkeyscommonprefix}{0}

\newcommand{\solanabrokenkeyscommonsuffix}{0}

\newcommand{\sshtotalsigs}{264,318,026}

\newcommand{\sshtotalkeysecdsa}{11,737,653}
\newcommand{\sshtotalsigsecdsa}{264,318,026}
\newcommand{\sshtotaltwosigkeysecdsa}{11,330,216}

\newcommand{\sshbrokenkeys}{4}

\newcommand{\sshbrokenkeysreuse}{1}

\newcommand{\sshbrokenkeysxkey}{0}

\newcommand{\sshbrokenkeyssinglesig}{0}

\newcommand{\sshbrokenkeyszeroprefix}{0}

\newcommand{\sshbrokenkeyszerosuffix}{0}

\newcommand{\sshbrokenkeyscommonprefix}{0}

\newcommand{\sshbrokenkeyscommonsuffix}{3}

\newcommand{\tlstotalsigs}{627,056,830}

\newcommand{\tlstotalkeysecdsa}{11,300,062}
\newcommand{\tlstotalsigsecdsa}{627,056,830}
\newcommand{\tlstotaltwosigkeysecdsa}{11,242,806}

\newcommand{\tlsbrokenkeys}{3}

\newcommand{\tlsbrokenkeysreuse}{3}

\newcommand{\tlsbrokenkeysxkey}{0}

\newcommand{\tlsbrokenkeyssinglesig}{1}

\newcommand{\tlsbrokenkeyszeroprefix}{0}

\newcommand{\tlsbrokenkeyszerosuffix}{0}

\newcommand{\tlsbrokenkeyscommonprefix}{0}

\newcommand{\tlsbrokenkeyscommonsuffix}{0}

\newcommand{\cardanoslots}{195,380,806}
\newcommand{\bitcoinblockheight}{962,840}
\newcommand{\ethereumblockheight}{25,772,924}
\newcommand{\solanaepochs}{11}

\newcommand{\ourcutoff}{2026-08}
\newcommand{\ourminbiasbits}{$6$\,($256$)}

\newcommand{\pwhdwhcutoff}{2012--04}                
\newcommand{\pwhdwhsigs}{$\approx\!9.1$\,M\,(SSH)}  
\newcommand{\pwhdwhkeys}{$281$}                     

\newcommand{\pwboscutoff}{2013--08}                 
\newcommand{\pwbossigs}{$47.1$\,M\,(BTC)}           
\newcommand{\pwboskeys}{$158$}                      

\newcommand{\pwcourtoiscutoff}{n/r}                 
\newcommand{\pwcourtoissigs}{n/r}                   
\newcommand{\pwcourtoiskeys}{n/r}                   

\newcommand{\pwboeckcutoff}{n/r}                    
\newcommand{\pwboecksigs}{n/r}                      
\newcommand{\pwboeckkeys}{$1$}                      

\newcommand{\pwvalsordacutoff}{n/r}                 
\newcommand{\pwvalsordasigs}{n/r}                   
\newcommand{\pwvalsordakeys}{n/r}                   

\newcommand{\pwsbmcutoff}{n/r}                      
\newcommand{\pwsbmsigs}{n/r}                        
\newcommand{\pwsbmkeys}{$\geq\!719$}                

\newcommand{\pwbrengelcutoff}{2018--01}             
\newcommand{\pwbrengelsigs}{$647.1$\,M}             
\newcommand{\pwbrengelkeys}{$2,537$}                

\newcommand{\pwbreitnercutoff}{2018--09}            
\newcommand{\pwbreitnersigs}{$1.75$\,B\,(total)}    
\newcommand{\pwbreitnerkeys}{$1,648$}
\newcommand{\pwbreitnerbits}{$8$\,($256$)}          
\newcommand{\pwbreitnerminrecovered}{$32$}          

\newcommand{\pwmacchetticutoff}{n/r}                
\newcommand{\pwmacchettisigs}{n/r}                  
\newcommand{\pwmacchettikeys}{n/r}                  

\newcommand{\pwrowecutoff}{2022--05}                
\newcommand{\pwrowesigs}{$2.14$\,B}                 
\newcommand{\pwrowekeys}{$873$}                     

\newcommand{\pwbaeumercutoff}{n/r}                  
\newcommand{\pwbaeumersigs}{n/r}                    
\newcommand{\pwbaeumerkeys}{$0$}                    
\newcommand{\pwbaeumerbits}{$9$\,($521$)}           

\newcommand{\pwjacquotcutoff}{2024--06}             
\newcommand{\pwjacquotsigs}{n/r}                    
\newcommand{\pwjacquotkeys}{$3,620$}                

\newcommand{\forensicsdate}{2026-08-19}

\newcommand{\cardanowallets}{779}

\newcommand{\cardanowalletstopeight}{8}
\newcommand{\cardanowalletstopeightpct}{39}

\newcommand{\cardanocyclicclusters}{771}

\newcommand{\cardanosinglesigpct}{68.6}

\newcommand{\cardanofundsunrecovered}{659,331}

\newcommand{\solanareusefirstdate}{2023-01-16}
\newcommand{\solanareuselastdate}{2025-06-11}

\newcommand{\solanasweeptestn}{200}

\newcommand{\solanasweeptestrecoverablepct}{96.5}

\newcommand{\solanasweeptestunrecoverablepct}{0.5}

\newcommand{\solanaresidualfunds}{10,411.98}

\newcommand{\solanaliveresidualkeys}{3}

\newsavebox{\markfullbox}\newsavebox{\markhalfbox}\newsavebox{\markemptybox}
\sbox{\markfullbox}{\tikz[baseline=-0.5ex]{\fill (0,0) circle (0.42ex);}}
\sbox{\markemptybox}{\tikz[baseline=-0.5ex]{\draw[line width=0.4pt] (0,0) circle (0.42ex);}}
\sbox{\markhalfbox}{\tikz[baseline=-0.5ex]{\fill (0,0.42ex) arc (90:270:0.42ex) -- cycle;
    \draw[line width=0.4pt] (0,0) circle (0.42ex);}}
\DeclareRobustCommand{\markfull}{\usebox{\markfullbox}}
\DeclareRobustCommand{\markempty}{\usebox{\markemptybox}}
\DeclareRobustCommand{\markhalf}{\usebox{\markhalfbox}}

\providecommand{\ch}[1]{\multicolumn{1}{c}{\rotatebox[origin=l]{90}{#1}}}
\providecommand{\chr}[1]{\multicolumn{1}{r}{\rotatebox[origin=l]{90}{#1}}}
\providecommand{\nocover}{---}
\providecommand{\artyes}{\ding{51}}
\providecommand{\artno}{\ding{55}}

\begin{document}

\title{Harvesting Private Keys at Internet Scale: A Ten Billion Signature Study of Weak Nonces in Digital Signatures}

\author{
  \IEEEauthorblockN{
    Samson Umezulike\,\orcidlink{0009-0009-7723-1281}\IEEEauthorrefmark{1}\IEEEauthorrefmark{4},
    Fabian Bäumer\,\orcidlink{0009-0006-5569-6625}\IEEEauthorrefmark{2},
    Sebastian Strasda\,\orcidlink{0009-0008-8517-4590}\IEEEauthorrefmark{1},\\
    Sebastian Schinzel\,\orcidlink{0000-0002-7944-5488}\IEEEauthorrefmark{1}\IEEEauthorrefmark{3},
    Marcus Brinkmann\,\orcidlink{0000-0001-5649-6357}\IEEEauthorrefmark{2},
    Fabian Ising\,\orcidlink{0000-0001-9852-1231}\IEEEauthorrefmark{1}\IEEEauthorrefmark{4}
  }
  \IEEEauthorblockA{\IEEEauthorrefmark{1}Fraunhofer SIT and National Research Center for Applied Cybersecurity ATHENE, Germany}
  \IEEEauthorblockA{\IEEEauthorrefmark{2}Ruhr University Bochum, Germany}
  \IEEEauthorblockA{\IEEEauthorrefmark{3}Münster University of Applied Sciences, Germany}
  \IEEEauthorblockA{\IEEEauthorrefmark{4}HNFIZ Cybersecurity, Germany}
}

\IEEEoverridecommandlockouts
\makeatletter\def\@IEEEpubidpullup{6.5\baselineskip}\makeatother
\IEEEpubid{\parbox{\columnwidth}{
		Network and Distributed System Security (NDSS) Symposium 2027\\
        22--26 March 2027, Seoul, Republic of Korea\\
        ISBN 978-1-970672-09-1\\
        https://dx.doi.org/10.14722/ndss.2027.[23$|$24]xxxx\\
		www.ndss-symposium.org
}
\hspace{\columnsep}\makebox[\columnwidth]{}}

\maketitle

\begin{abstract}
Commonly deployed elliptic curve signature schemes require a unique per-signature ephemeral secret, called a \emph{nonce}, that must remain unpredictable to an attacker. Revealing or reusing a nonce directly exposes the private key, while partially predictable nonces or nonces with fixed bits can enable key recovery from only a few signatures. Standards warn of these dangers and prescribe randomness, deterministic generation from secret values, or a combination of both---but the mathematical constructions do not prevent implementations from reusing nonces or generating predictable ones, and signatures with such nonces remain valid.

We evaluated over 10 billion \acrshort{ECDSA}, Schnorr, and \acrshort{EdDSA} signatures from \numspell{\numsources} sources, spanning blockchains and network security protocols. To our knowledge, this is the first study to analyze Schnorr and \acrshort{EdDSA} signatures at this scale. Beyond biased nonces, we find cross-key nonce reuse: wherever a single operator signs for many keys in one operation, a shared nonce exposes all of them. In total, we recover \totalrecovered{}~private keys holding about 6.6~million USD, mostly from \bitcoinschnorrbrokenkeyshnp{} Bitcoin Taproot keys whose wallets hold 98\%~of the funds. Our findings show that silent but exploitable nonce-generation failures persist in active real-world deployments, even for schemes with well-specified nonce-generation procedures.
\end{abstract}
\glsresetall{}
\section{Introduction}

The \gls{ECDSA} and Schnorr-family elliptic curve signature schemes are among the most widely deployed cryptographic primitives: they underpin the security of major ecosystems by authenticating blockchain transactions, connections in \gls{TLS} and \gls{SSH}, and by providing integrity for \gls{DNSSEC}. These schemes share the need for an ephemeral, secret \emph{number used once (nonce)}, whose reuse or partial leakage can expose the long-term signing key. \gls{ECDSA} implementations have repeatedly suffered from nonce reuse~\cite{RAID:BreRos18} and structured nonce biases~\cite{FC:BreHen19}, leading to real-world full private-key recovery through publicly available signed messages, without the need for side-channel measurements or direct nonce leakage. These failures are catastrophic for security, with particularly dire consequences in cryptocurrencies, where vulnerable keys can directly endanger funds. Nonce reuse is already known to be actively monitored and exploited by threat actors in cryptocurrencies~\cite{FC:JacDon26}.

A commonly accepted mitigation strategy for these flaws is to derive nonces deterministically from the message to be signed and the signing key.  
For example, Ed25519 is a widely deployed \gls{EdDSA} variant that computes each nonce deterministically from a key-specific secret prefix and the message. Relatedly, Bitcoin's BIP340~\cite{bip0340} specifies Schnorr signatures (Taproot) with key-dependent derivation, by default hardened with auxiliary randomness into a synthetic nonce.

In this paper, we present a security analysis of the largest \gls{ECDSA} signature dataset to date, with \totalecdsasigs{} signatures from TLS, SSH, DNSSEC, Bitcoin, Ethereum, Solana, and Cardano. For selected sources, we extended existing analyses with stepping temporal windows to detect biased nonce generation that was later fixed; this yielded \windowsrecovered{}~additional recoveries. Furthermore, for selected sources, we expand the search for biased nonces from prefixes and suffixes to unknown byte-aligned internal positions. Overall, we recovered \ecdsarecovered{} \gls{ECDSA} secret keys. 
Surprisingly, despite Breitner and Heninger's analysis~\cite{FC:BreHen19} being public since 2019, similar failures still affect cryptocurrency wallets active today.

Furthermore, we extended Breitner and Heninger's analysis of \gls{ECDSA} signatures in public key infrastructure (public TLS and SSH servers)~\cite{FC:BreHen19} with DNSSEC data, yielding only a few vulnerable deployments and showing that nonce-generation issues here seem much rarer than in blockchain environments. In total, we recovered \tlsbrokenkeys{} TLS and \sshbrokenkeys{} SSH private keys, plus \dnssecbrokenkeys{} mainly expired DNSSEC private keys.

This study is also the first large-scale measurement of BIP340 (\bitcointotalsigsschnorr{}~signatures), employing key-dependent nonce generation, and Ed25519 (\totaledwardsTwoFiveFivesigs{}~signatures across Cardano's complete history and a stride sample of Solana), with fully deterministic nonces, which by default should be immune to nonce abuse. Bitcoin's BIP340 signatures, despite their specified synthetic nonce derivation, surprisingly yielded \schnorrrecovered{} recoverable keys, holding $\approx$\bitcoinschnorrfunds{}~BTC at the cutoff date. Moreover, despite their use of Ed25519, we found cross-key nonce reuse on Solana and Cardano, where a nonce was shared among the co-signers of a single transaction. This resulted in at least \cardanowallets{} compromised Cardano wallets (\cardanobrokenkeysxkey{} private keys) and \solanabrokenkeysxkey{} compromised Solana private keys; the associated wallets were mostly empty in both cases. For Cardano, the corresponding wallets are empty by construction, whereas on Solana, the funds associated with the recoverable keys were swept in June 2026, plausibly by an attacker. We also detected \cardanobrokenkeyskeqh{} Cardano private keys recoverable from a single signature because the nonce equaled the message hash, as Beosin~\cite{cardano-blogpost} previously described.

To our knowledge, this study is the first to publicly describe vulnerable nonce handling in cryptocurrencies that still endangers 7-figure funds (in USD) held by wallets active at the time of writing. Because cryptocurrencies treat pseudonymity as a core property, responsibly disclosing our findings to affected wallet owners is challenging and, in many cases, impossible. We discuss possible strategies for responsible disclosure of these types of vulnerabilities in cryptocurrencies and weigh chances of success against ethical considerations.

Taken together, our findings show that signatures observed in the real world can exhibit exploitable nonce failures even for technologies with key-dependent nonce generation.  

\paragraph{Our Contributions} 
\begin{enumerate}
    \item We present the first deployment-scale measurement of schemes with key-dependent nonce generation: BIP340 (\bitcointotalsigsschnorr{}~signatures) and Ed25519 on Cardano, Solana, and DNSSEC \calc{\totaledwardsTwoFiveFivesigs{}}. Both schemes fail in practice---we recover \bitcoinschnorrbrokenkeyshnp{}~BIP340 keys from nonce biases, and \cardanobrokenkeysxkey{} Cardano keys (\cardanowallets{}~wallets) and \solanabrokenkeysxkey{} Solana keys from cross-key nonce reuse. The BIP340 wallets alone hold $\approx${\bitcoinschnorrfundsusd{}}~USD.

    \item We show that cross-key nonce reuse tracks the signing architecture rather than the scheme: it appears wherever one operator signs for many keys in a single operation---Cardano consolidations, Solana fee payers, and managed DNSSEC providers (\dnssecbrokenkeys{}~keys)---and is near-absent for TLS and SSH (\tlsbrokenkeys{} and \sshbrokenkeys{}).
    
    \item We broaden real-world bias detection along three axes, over the largest signature corpus to date (\totalecdsasigs{}~ECDSA signatures and \totaledwardsTwoFiveFivesigs{}~EdDSA signatures): prefix or suffix biases as small as 6 fixed bits given \sixbitneededsigs{}~signatures per key; biases at arbitrary byte-aligned internal positions (\ehnprecovered{}~keys) via an \gls{EHNP} formulation; and non-overlapping chronological windows (\bitcoinschnorrbrokenkeyswindow{}~recovered BIP340 keys which only produced biased nonces temporarily).
    
    \item We build and release a streaming-capable analysis pipeline that supports incremental reassessment as signatures accumulate. Across all datasets, our pipeline recovers \totalrecovered{} distinct private keys (or private signing scalars for \gls{EdDSA}) from \totalsigs{} analyzed signatures by the dataset cutoff dates reported in \cref{sec:sources}.
\end{enumerate}
\section{Background}
\label{sec:background}

\subsection{Nonce-based Elliptic Curve Digital Signature Algorithms}
\label{sec:background:ecc}

Many elliptic-curve signature schemes originate from the discrete-logarithm signatures of ElGamal~\cite{C:ElGamal84} and Schnorr~\cite{JC:Schnorr91}. We consider three widely deployed variants: \gls{ECDSA}~\cite{FIPS1402}, Ed25519 (\gls{EdDSA})~\cite{rfc8032}, and BIP340 Schnorr signatures~\cite{bip0340} introduced to Bitcoin by the Taproot upgrade.

Despite structural differences, all three schemes rely on a per-signature secret scalar~$k$, called a \emph{nonce}. The security of all schemes critically depends on $k$ being unpredictable and never reused. Any leakage, bias, or reuse of nonce values can lead to recovery of the long-term secret key, either directly or by solving an instance of the \gls{HNP} (cf. \cref{sec:background:hnp}).

\paragraph{Notation}

We denote elliptic-curve points by uppercase letters and scalars by lowercase letters. Let $G$ be a generator of a cyclic group of prime order~$n$; all scalar arithmetic is mod~$n$ unless stated otherwise. The secret key is a scalar~$d \in \left[1, n - 1\right]$ and its public key is the point~$Q = dG$. For each signature, a nonce~$k \in \left[1, n - 1\right]$ is sampled. We use this notation consistently across all three schemes. In particular, we use $k$ for the nonce and $R$ for the corresponding nonce point. For any point~$R$, $R_\mathrm{x}$ and $R_\mathrm{y}$ denote its affine x- and y-coordinates. 

\paragraph{Schnorr-Type Signatures}

Ed25519 and BIP340 follow the Schnorr structure. For a given nonce~$k$ and message~$m$, the signer computes the signature~$(R, s)$ as $R \equiv kG$, $e \equiv \mathrm{H}(R || Q || m) \mod n$, and $s \equiv k + ed \mod n$. Verification checks $sG = R + eQ$. The exact hash construction and encoding rules differ between schemes, but the core signing relation is the same.

\paragraph{ECDSA}

Unlike Ed25519 and BIP340, \gls{ECDSA} does not follow the Schnorr signature structure, but instead inherits its structure as the elliptic-curve variant of DSA. An \gls{ECDSA} signature~$(r,s)$ on a message~$m$ using nonce~$k$ is computed as $r \equiv (kG)_\mathrm{x}$ and $s \equiv k^{-1}(\mathrm{H}(m) + rd) \mod n$. Unlike Schnorr schemes, \gls{ECDSA} does not transmit the full nonce point~$R=kG$, but a value derived from its x-coordinate.

\paragraph{Nonce Generation}

In classical \gls{ECDSA}, $k$ is sampled uniformly at random. RFC~6979~\cite{rfc6979} optionally defines a deterministic construction of $k$ from the private key and message hash. Ed25519 also derives $k$ deterministically from a secret prefix and the message, while BIP340 uses a hash-based construction optionally combined with auxiliary randomness. In all cases, the signature verification equation remains unchanged and does not reveal how $k$ was generated.

\paragraph{Security Relevance}

All schemes share the same fundamental property: the nonce $k$ is hidden but algebraically linked to the secret key $d$ through the signature equation. If $k$ is known or partially constrained, the private key can be recovered. If the same nonce is reused across signatures, the system becomes solvable directly. These observations form the basis of the \gls{HNP} and \gls{EHNP} attacks described in the following sections.

\subsection{The Hidden Number Problem}
\label{sec:background:hnp}

The \gls{HNP} was introduced by Boneh and Venkatesan in~\cite{C:BonVen96} and soon applied to DSA~\cite{Nguyen2001} and \gls{ECDSA} key recovery~\cite{DCC:NguShp03}.

\begin{definition}[\acrlong{HNP}]
Let $n \in \mathbb{N}$ be a prime and $\alpha \in [1, n - 1]$. Given $m$ pairs of integers $\left(t_i, a_i\right)$ such that
\begin{equation*}
    a_i + k_i - t_i \cdot \alpha \equiv 0 \mod n,
\end{equation*}
where all $k_i \in \mathbb{Z}$ are unknown and satisfy $|k_i| < B$ for some known bound $B < n$, recover the hidden number $\alpha$.
\end{definition}

$B$ is commonly defined as $B = 2^{\ell(n)-l}$ for some integer $l$ less than the bit-length of n, $\ell(n)$. $a_i$ represents the $l$ \glspl{MSB} and $k_i$ represents the $\ell(n)-l$ \glspl{LSB} of $t_i\cdot \alpha \bmod n$.

To allow for more known and unknown values, \cite{SAC:HlaRos06} presents the \gls{EHNP} as a generalized version of the \gls{HNP}, and the \gls{HNP2H} as a specific version of the \gls{EHNP}. We define an even more specific version that fixes the two holes (read: unknowns) in the most and least significant bits of $t_i\alpha$, i.e. an interior window is known.

\begin{definition}[\acrlong{HNP2H}]
Let $n \in \mathbb{N}$ be a prime and $\alpha \in [1, n - 1]$. Given $m$ pairs of integers $\left(t_i, a_i\right)$ such that
\begin{equation*}
    a_i + 2^\rho k^H_i + k^L_i - t_i \cdot \alpha \equiv 0 \mod n,
\end{equation*}
where $\rho$ is known and the unknown integers $k^H_i$, $k^L_i$ satisfy $|k^H_i| < B_H$ and $|k^L_i| < B_L$ for known bounds $B_L = 2^{l_L} \le 2^\rho$ and $B_H = 2^{l_H}$ with  $2^\rho B_H \le n$, recover the hidden number $\alpha$.
\end{definition}
 
The \gls{HNP} and \gls{HNP2H} can be solved using lattice basis reduction, as described in \cref{app:hnp}.

\subsection{Constructing the HNP from Signatures}
\label{sec:background:sigs-to-hnp}

With partial information about the nonces~$k_i$ of a set of signatures $(R_i, s_i)$, or $(r_i, s_i)$ in the case of \gls{ECDSA}, an attacker can recover the private key by applying the \gls{HNP}. We first give the construction for small nonces and then extend that to other types of nonce biases.

\paragraph{HNP Construction}

The signing equations of both Schnorr/\gls{EdDSA} and \gls{ECDSA} can be rearranged to the HNP equation $a_i - k_i + t_i d \equiv 0 \bmod n$ with publicly computable $a_i, t_i$. For Schnorr/\gls{EdDSA}, $a_i = -s_i, t_i = -e_i$, for \gls{ECDSA}, $a_i = -s_i^{-1}h_i, t_i = s_i^{-1}r_i$. Assume that for each signature, the first $l$ bits of the nonce $k_i$ are zero, then $k_i < B = 2^{\ell(n) - l}$ is precisely an HNP instance.

\paragraph{Bias Types, Bias Positions, and Bias Classes}

For the remainder of this work, we refer to a set of nonces as \emph{biased} if bits of the nonces are fixed and shared between all nonces in the set. The \emph{bias type} indicates the nature of these bits. If the fixed bits are all zero, we call this a \emph{zero} bias; otherwise, we call it a \emph{common} bias. The attack is possible for any constellation of biased bits, including bits in the middle of the nonce or in multiple segments~\cite{CiC:DeMHen24}. However, we limit our efforts to biases that occur in a single segment, since guessing multiple segments is computationally infeasible for our data set. The \emph{bias position} describes which of the nonce bits are fixed: \emph{prefix} denotes a bias in the nonce's \glspl{MSB}, and \emph{suffix} in the \glspl{LSB}. The third option is a bias in an \emph{offset}-$\beta$ position, where the bias appears after the $\beta$ \glspl{LSB}. The suffix position could be described as offset-$0$. We omit $\beta$ where irrelevant. We refer to the combinations of bias type and bias position as \emph{bias classes}, resulting in four different \gls{HNP} and two \gls{EHNP} constructions:

\begin{itemize}
    \item \emph{Zero Prefix}: In this case, the $l$ \glspl{MSB} of $k_i$ are zero. This is the construction given above.
    
    \item \emph{Zero Suffix}: In this case, the $l$ \glspl{LSB} of the nonces $k_i$ are zero, so $k_i = 2^l k_i'$ for some $k_i' < B$. By substitution, $a_i + 2^l k_i' - t_i \cdot d \equiv 0 \bmod n$. Multiplying both sides by $2^{-l}$ yields an instance of the \gls{HNP} with samples $a_i' \equiv 2^{-l}a_i \bmod n$, $t_i' \equiv 2^{-l}t_i \bmod n$.
    
    \item \emph{Common Prefix}: In this case, the $l$ \glspl{MSB} are fixed but non-zero; hence, $k_i = k_i' + c$ for some $k_i' < B$ and $B \leq c < n$. To eliminate the common prefix $c$, rearrange one equation for $c \equiv -(-a_i + k_0 - t_i \cdot d) \bmod n$. Then, substitute $c$ in the other equations to obtain an instance of the \gls{HNP} where $k^\ast_i \equiv k_i - k_0 \bmod n$, $a^\ast_i \equiv -a_i + a_0 \bmod n$, $t^\ast_i \equiv t_i - t_0 \bmod n$. In this instance, we have $k^\ast_i < 2B$~\cite{FC:BreHen19}, i.e., one bit of the bias is lost.
    
    \item \emph{Common Suffix}: For nonces with unknown fixed \glspl{LSB}, the transformation is analogous to the case with fixed zero \glspl{LSB}---multiplication with $2^{-l} \bmod n$ transforms it to a common prefix bias.
    
    \item \emph{Zero Offset-$\beta$}: In this case, the $\beta$ \gls{LSB} at positions $(0, \dots, \beta-1)$ are unbiased and the following $l$ bits at positions $(\beta, \dots, \beta+l-1)$ are zero. Then $k_i = 2^\rho k^H_i + k^L_i$ with $\rho = \beta + l, k^L_i < B_L = 2^\beta, k^H_i < B_H = \lceil n/2^\rho \rceil$. $(a_i, t_i)$ are constructed as in the Zero Prefix case.

    \item \emph{Common Offset-$\beta$}: This is reduced to the case of Zero Offset by subtracting one sample, analogous to the case of Common Prefix.
\end{itemize}

\section{Recovering Nonces}
\label{sec:methodology}

This section describes how we analyze signatures and recover private keys from vulnerable nonces. For details on how we collect the corpus of analyzed signatures, see \cref{sec:sources}. The recovered keys are characterized in \cref{sec:findings}. No recovered key was ever used to sign (see \nameref{sec:ethics}).

We assume a passive adversary who observes only published signatures and public keys, with no side-channel, timing, or implementation access. Only for our analysis of the findings did we additionally read public metadata such as balances and transaction histories. We consider a nonce recoverable if it can be feasibly computed from the signatures in our dataset and public information alone, without access to secret or implementation-specific information. As described in \cref{sec:background:ecc}, recovering the nonce is equivalent to recovering the secret signing key.

We can apply these three families of methods to all three schemes (\gls{ECDSA}, BIP340, and \gls{EdDSA}); however, due to CPU-time constraints, we did not apply all attacks to all sources. For details on which method was applied to which source, see \cref{tab:signature_sources}. We present them in \cref{sec:methodology:singlebreak,sec:methodology:reuse,sec:methodology:bias_analysis} in increasing order of CPU cost per attempted key recovery.

We verify each recovered key against its public key~$Q$, ruling out false positives. The number of signatures required to recover a private key depends on the bias type and size, the quality of lattice basis reduction, the allocated CPU time, and the targeted recovery success probability. We calibrate this number through experiments on synthetic data as described in \cref{sec:methodology:params}. We then schedule the attacks as described in \cref{sec:methodology:scheduling}.

\subsection{Single-Signature Breaks}
\label{sec:methodology:singlebreak}

Some nonces are weak enough to expose the private key from a single signature. Each test is inexpensive, so we run all of them on every signature. Since \gls{ECDSA} publishes only $r = R_\mathrm{x}$ and $R_\mathrm{x} = (-R)_\mathrm{x}$, the nonce point $R$ cannot be uniquely reconstructed, so we test both signs. BIP340 Schnorr fixes the sign by requiring the nonce point $R$ to have even $R_\mathrm{y}$, while \gls{EdDSA} uniquely encodes $R$; thus, the sign is known in both cases. For the following tests, we make reasonable guesses about the nonce's structure using only public data, compute the corresponding nonce point, and compare it with the published one. If the two points are equal, we have successfully guessed the nonce and can recover the private key directly.

\begin{itemize}
    \item \textbf{Nonce derived from the message.~\cite{cardano-blogpost}} Instead of deriving a deterministic nonce from a secret value and the message (e.g., $k=\mathrm{H}(seed||m)$ for \gls{EdDSA}), a signer might omit the secret value. This results in a nonce derived solely from public message data: $k=h$ for \gls{ECDSA}, where $h$ is the message hash, and $k = \mathrm{H}(m)$ for \gls{EdDSA}.
    
    \item \textbf{Small nonce.~\cite{FC:BreHen19}} While small nonces are not directly detectable from the signature (since $R_\mathrm{x}$ is a full-width field element even for $k = 1$), we can enumerate $k < 2^{32}$, with $2^{32}$ chosen as a computational cost bound. We precalculate the set $\{ kG \mid 0 \leq k < 2^{32} \}$ and build a Bloom filter over it for efficient screening. We confirm each hit with the baby-step giant-step method, which efficiently solves the resulting bounded discrete logarithm problem.
    
    \item \textbf{Nonce equal to the private key.} A signer may use the private key in place of the nonce, resulting in $k=d$ and thus $R = Q$. We derived this test from nonce-reuse cases observed in the wild.
    
    \item \textbf{Nonce derived from the public key.} A signer might use a coordinate of the public key ($k = Q_\mathrm{x}$ or $k = Q_\mathrm{y}$) as the nonce. We included this test as an extension of the ``nonce equal to the private key'' test, but observed no occurrences.
\end{itemize}

\subsection{Nonce Reuse}
\label{sec:methodology:reuse}

When two signatures under the same private key have the same nonce point~$R$ (or the same $R_\mathrm{x}$ in \gls{ECDSA}) but sign different messages, they trivially reveal the private key, possibly after accounting for the  $\pm k$ ambiguity in \gls{ECDSA}.

However, the same nonce point~$R$ can also occur across different keys when the same nonce is reused. While this does not immediately reveal the corresponding private keys, they can be recovered whenever the resulting system of linear equations has a unique solution.
To find sets of signatures that satisfy this requirement, we follow the approach of~\cite{RAID:BreRos18}, which reduces the problem to cycle detection in an undirected bipartite graph. Given a set of signatures $(R_i, s_i)$ with corresponding public keys $Q_i$, we construct the graph $G = (V_Q \cup V_R, E)$, where $V_Q = \{Q_i\}$ and $V_R = \{R_i\}$. Two vertices $Q \in V_Q$ and $R \in V_R$ are connected (i.e., $\{Q,R\} \in E$) if our dataset contains a signature with nonce point~$R$ under public key~$Q$. A cycle in $G$ yields a uniquely solvable system of linear equations, revealing all nonce values and private keys associated with nodes on the cycle or connected to it by a path. In particular, nonce reuse under the same private key yields a 2-cycle in $G$.

For \gls{ECDSA}, where only the x-coordinate of $R$ is included in the signature, the nonce values $k$ and $n-k$ yield the same value of $r$. Consequently, each signature sharing an $r$ value may correspond to either sign of the nonce ($k$ or $n-k$), resulting in different candidate solutions for the private keys~\cite{RAID:BreRos18}. We handle this ambiguity by testing all $2^{c-1}$ possible sign assignments for a $c$-cycle. The signs of nodes connected to the cycle can then be determined by verifying $dG=Q$ for private-key candidates and $(kG)_\mathrm{x}=r$ for nonce candidates.

\subsection{Lattice Attacks}
\label{sec:methodology:bias_analysis}

In this work, a nonce bias is a set of bit positions whose value is fixed across a key's nonces. We recover the private key from such nonces with a lattice attack on the \gls{HNP} (\cref{sec:background:sigs-to-hnp}). The construction is the same for \gls{ECDSA}, Schnorr, and \gls{EdDSA}, but because of differences in point representation we need to be careful with normalization.

In some sources the $k$ value may have been replaced with $n-k$ due to normalization, such as the low-s-normalization in Bitcoin and Ethereum or the even-Y normalization in Schnorr. While this does not affect the recovery of zero-type biases, detecting common-type biases in these signatures requires additional effort. We attempt all combinations of signs for up to three signatures with ambiguous orientation, i.e., we do not bruteforce a sign for a Bitcoin signature with a high $s$ value since it was obviously not normalized. If more than 3 signatures have ambiguous orientation, or for offset-position, we perform one attempt as-is.

For the description of biases we detect, refer to \cref{sec:background:sigs-to-hnp}. We attack prefix and suffix biases with the standard \gls{HNP} construction, and interior offsets with the \gls{EHNP} construction, which allows unknown bits on both sides of the fixed run. We search for interior common-type biases of at least 16~bits size in \secp{256k1}, \secp{256r1} and Ed25519. Since the offset position must be guessed, we iterate over all byte-boundaries, requiring 30 times as many attempts as prefix or suffix.

We use the $\alpha$-elimination optimization (cf. \cref{app:hnp}) for all prefix and suffix attempts. We apply the centering optimization only to zero-type prefix and suffix attempts for sources without normalization since the requirement $0 < k < B$ does not hold for normalized signatures and the common-type construction already centers $k$ around $0$. In the Kannan embedding, we use $\tau = \left\lceil 2^{l-1}/\sqrt{3} \right\rceil$ for an $l$-bit bias.

The lattice attacks on HNP and EHNP are based on a generic algorithm for lattice basis reduction, of which there exist several implementations. We compared LLL, \flatter{}~\cite{C:RyaHen23}, and BKZ at different block sizes (see \cref{app:hnp}). BKZ with block size~20 gave the best trade-off between running time and recovery strength at our lattice sizes, and we use it throughout. After lattice reduction, we test each row of the reduced basis that contains the marker $\tau$ by deriving $d$ and checking if $dG = Q$, resulting in up to $m+1$ (for $m$ signatures) elliptic curve multiplications per attack, which is negligible computational overhead but makes recovery more robust in case the correct solution is not returned as the first vector.

\subsection{Attack Parameters}
\label{sec:methodology:params}

The signature count $m$ needed to exploit a bias of size $b$ governs feasibility. At a minimum, the total number of leaked bits must be at least the nonce bit length, so that $m\,b \ge \log_2 n$, but in practice a lattice attack requires more signatures than this lower bound suggests~\cite{FC:BreHen19}. More advanced methods can push recovery closer to this bound~\cite{EC:AlbHen21,TCHES:SETA22,TCHES:XDWL23,AC:GWHH24}, but their cost is prohibitive at our scale, so we do not use them. A larger $m$ also increases the cost of each attempt, creating a trade-off between recovery capability and computational cost.

We do not know in advance whether a key's nonces are biased or by how much, so for each curve and bias class, we need to choose a signature count $m = f(b)$ that enables key recovery for a bias of size-$b$ while remaining computationally affordable. We use $f(b) = \left\lceil \log_2 n/(b - x) \right\rceil$, where $x$ can be interpreted as bits of information per sample lost in the lattice construction, reflecting the practical gap above the information-theoretic minimum. This empirical model matches the relationship we observe between bias size and the required signature count.

We choose $x$ by an initial calibration. For a given curve and bias class, at the smallest bias $b_{\min}$ we intend to target, we create signatures carrying a synthetic $b_{\min}$-bit bias and raise the count until the lattice reduction recovers all 100 test keys, giving the smallest working count $m_{\min}$. For a zero bias, inverting the formula gives $x = b_{\min} - \log_2 n \,/\, m_{\min}$. A common bias subtracts one reference signature to cancel its shared constant, so it needs $f(b)+1$ and we invert at $b_{\min}$ with that sample removed: $x = b_{\min}-\log_2 n/(m_{\min}-1)$.

Calibrating at the hardest bias makes the resulting counts conservative for larger biases.

The smallest bias we target is a per-curve choice---\secpKOneminbias{} bits on the 256-bit curves (\secp{256k1}, \secp{256r1}, Ed25519), \secpRThreeEightFourminbias{} on \secp{384r1} and Ed448, and \secpRFiveTwoOneminbias{} on \secp{521r1}---set above the theoretical feasibility floor near four bits, below which the required signature count and lattice dimension grow prohibitively, making solving unfeasible across the scale of eligible keys.

\subsection{Signature Selection and Scheduling}
\label{sec:methodology:scheduling}

We schedule attacks incrementally as signatures accumulate, running available attacks as soon as enough signatures are available: single-signature breaks are checked immediately, nonce reuses are checked against the whole corpus as soon as a new signature is added, and bias sizes are re-evaluated as soon as enough signatures from a key become available.

Evaluating $f(b)$ over the bias sizes maps many of them to the same required signatures count. For each count, the smallest recoverable bias also covers all larger ones, so we pair each count with this smallest bias and run only the corresponding lattice attack. Keys are grouped by source; for a key seen in two or more sources (i.e., \crosssourcekeys{} keys), we additionally run a pooled attack over its signatures merged across all sources.

When a key has more signatures than an attack needs, we must choose which subset to use. By default, we select the $m$ oldest signatures. However, for a long-lived key whose nonces were weak only during a temporally bounded interval---for instance, a single software version---the oldest signatures may miss the bias. Instead of repeating the attack $2m$ times on randomly selected subsets, as Breitner and Heninger~\cite{FC:BreHen19} do, we use a stepping window selection: we repeat the attack on the successive disjoint blocks $[0, m), [m, 2m), \dots$, where the first window corresponds to the $m$ oldest signatures. This provides better temporal locality for signatures, and is intended to catch faulty intermediate software versions used in signature generation. For TLS and SSH, sliding-window analysis is not meaningful because our data covers only a single collection period. Due to resource constraints, we exclude Solana and DNSSEC and restrict the stepping-window coverage for Bitcoin \gls{ECDSA} and Ethereum. We therefore apply the full stepping-window analysis only to Bitcoin Schnorr and Cardano.

\subsection{Computation time}
\label{sec:findings:computation}

We distribute the signature analysis work among worker processes running on a cluster of twelve AMD Epyc~7763 CPUs with 64~cores each. The analysis required a total of \totalcpuyears~CPU-years. Bitcoin (\bitcoincpuyears~CPU-years) and Ethereum (\ethmainnetcpuyears~CPU-years) together account for most of the total.

\section{Signature Sources}
\label{sec:sources}

In total, we collected \totalsigs{}~signatures from \totalkeys{}~keys generated from \numspell{\numsources} different sources. 
Below, we describe how we collected the corpus and describe the resulting sets by source. We keep every signature we collect, counting an identical re-observation only once. \cref{tab:signature_sources} gives an overview of collected keys and signatures per source.

\newcommand{\swdone}{\checkmark}
\newcommand{\swincomplete}{\textasciitilde}

\begin{table*}
    \caption{Per-source overview of signature sources and compromised keys, split by nonce-generation failure class (Columns~$12$--$20$). Column~$2$ indicates whether stepping-window signature selection was applied, with \swincomplete~indicating restricted coverage. Columns~$3$--$8$ indicate the curves for which signatures were analyzed.}
    \label{tab:signature_sources}
    \footnotesize
    \centering
    \begin{threeparttable}
    \setlength{\tabcolsep}{3pt}
    \begin{tabular}{l c c c c c c c r r r r r r r r r r r r}
    \toprule
     &  &  &  &  &  &  &  &  &  &  & \multicolumn{9}{c}{Compromised Keys} \\ \cmidrule(lr){12-20}
    Dataset & \ch{Stepping Window} & \ch{\secp{256k1}} & \ch{\secp{256r1}} & \ch{\secp{384r1}} & \ch{\secp{521r1}} & \ch{Ed25519} & \ch{Ed448} & \# Keys & \# Signatures & \makecell[r]{\# Keys\\$\geq 2$ sig} & \chr{Reuse} & \chr{Cross-key} & \chr{Single Signature} & \chr{Zero Prefix} & \chr{Zero Suffix} & \chr{Common Prefix} & \chr{Common Suffix} & \chr{Zero Offset} & \chr{Common Offset} \\
    \midrule
    \multicolumn{20}{l}{\emph{ECDSA}} \\
    Ethereum & \swincomplete & \markfull & \markempty & \markempty & \markempty & \markempty & \markempty & \ethmainnettotalkeysecdsa & \ethmainnettotalsigsecdsa & \ethmainnettotaltwosigkeysecdsa & \ethmainnetbrokenkeysreuse & \ethmainnetbrokenkeysxkey & \ethmainnetbrokenkeyssinglesig & \ethmainnetbrokenkeyszeroprefix & \ethmainnetbrokenkeyszerosuffix & \ethmainnetbrokenkeyscommonprefix & \ethmainnetbrokenkeyscommonsuffix & \ethmainnetbrokenkeyszerooffset & \ethmainnetbrokenkeyscommonoffset \\
    Bitcoin & \swincomplete & \markfull & \markempty & \markempty & \markempty & \markempty & \markempty & \bitcointotalkeysecdsa & \bitcointotalsigsecdsa & \bitcointotaltwosigkeysecdsa & \bitcoinecdsabrokenkeysreuse & \bitcoinecdsabrokenkeysxkey & \bitcoinecdsabrokenkeyssinglesig & \bitcoinecdsabrokenkeyszeroprefix & \bitcoinecdsabrokenkeyszerosuffix & \bitcoinecdsabrokenkeyscommonprefix & \bitcoinecdsabrokenkeyscommonsuffix & \bitcoinecdsabrokenkeyszerooffset & \bitcoinecdsabrokenkeyscommonoffset \\
    DNSSEC &  & \markempty & \markfull & \markfull & \markempty & \markempty & \markempty & \dnssectotalkeysecdsa & \dnssectotalsigsecdsa & \dnssectotaltwosigkeysecdsa & \dnssececdsabrokenkeysreuse & \dnssececdsabrokenkeysxkey & \dnssececdsabrokenkeyssinglesig & \dnssececdsabrokenkeyszeroprefix & \dnssececdsabrokenkeyszerosuffix & \dnssececdsabrokenkeyscommonprefix & \dnssececdsabrokenkeyscommonsuffix & \nocover & \nocover \\
    TLS &  & \markempty & \markfull & \markfull & \markempty & \markempty & \markempty & \tlstotalkeysecdsa & \tlstotalsigsecdsa & \tlstotaltwosigkeysecdsa & \tlsbrokenkeysreuse & \tlsbrokenkeysxkey & \tlsbrokenkeyssinglesig & \tlsbrokenkeyszeroprefix & \tlsbrokenkeyszerosuffix & \tlsbrokenkeyscommonprefix & \tlsbrokenkeyscommonsuffix & \nocover & \nocover \\
    SSH &  & \markempty & \markfull & \markfull & \markfull & \markempty & \markempty & \sshtotalkeysecdsa & \sshtotalsigsecdsa & \sshtotaltwosigkeysecdsa & \sshbrokenkeysreuse & \sshbrokenkeysxkey & \sshbrokenkeyssinglesig & \sshbrokenkeyszeroprefix & \sshbrokenkeyszerosuffix & \sshbrokenkeyscommonprefix & \sshbrokenkeyscommonsuffix & \nocover & \nocover \\
    \midrule
    \multicolumn{20}{l}{\emph{Schnorr}} \\
    Bitcoin & \swdone & \markfull & \markempty & \markempty & \markempty & \markempty & \markempty & \bitcointotalkeysschnorr & \bitcointotalsigsschnorr & \bitcointotaltwosigkeysschnorr & \bitcoinschnorrbrokenkeysreuse & \bitcoinschnorrbrokenkeysxkey & \bitcoinschnorrbrokenkeyssinglesig & \bitcoinschnorrbrokenkeyszeroprefix & \bitcoinschnorrbrokenkeyszerosuffix & \bitcoinschnorrbrokenkeyscommonprefix & \bitcoinschnorrbrokenkeyscommonsuffix & \bitcoinschnorrbrokenkeyszerooffset & \bitcoinschnorrbrokenkeyscommonoffset \\
    \midrule
    \multicolumn{20}{l}{\emph{EdDSA}} \\
    Solana &  & \markempty & \markempty & \markempty & \markempty & \markfull & \markempty & \solanatotalkeyseddsa & \solanatotalsigseddsa & \solanatotaltwosigkeyseddsa & \solanabrokenkeysreuse & \solanabrokenkeysxkey & \solanabrokenkeyssinglesig & \solanabrokenkeyszeroprefix & \solanabrokenkeyszerosuffix & \solanabrokenkeyscommonprefix & \solanabrokenkeyscommonsuffix & \nocover & \nocover \\
    Cardano & \swdone & \markempty & \markempty & \markempty & \markempty & \markfull & \markempty & \cardanototalkeyseddsa & \cardanototalsigseddsa & \cardanototaltwosigkeyseddsa & \cardanobrokenkeysreuse & \cardanobrokenkeysxkey & \cardanobrokenkeyssinglesig & \cardanobrokenkeyszeroprefix & \cardanobrokenkeyszerosuffix & \cardanobrokenkeyscommonprefix & \cardanobrokenkeyscommonsuffix & \cardanobrokenkeyszerooffset & \cardanobrokenkeyscommonoffset \\
    DNSSEC &  & \markempty & \markempty & \markempty & \markempty & \markfull & \markfull & \dnssectotalkeyseddsa & \dnssectotalsigseddsa & \dnssectotaltwosigkeyseddsa & \dnsseceddsabrokenkeysreuse & \dnsseceddsabrokenkeysxkey & \dnsseceddsabrokenkeyssinglesig & \dnsseceddsabrokenkeyszeroprefix & \dnsseceddsabrokenkeyszerosuffix & \dnsseceddsabrokenkeyscommonprefix & \dnsseceddsabrokenkeyscommonsuffix & \nocover & \nocover \\
    \midrule
    Total & ~ & ~ & ~ & ~ & ~ & ~ & ~ & \totalkeys & \totalsigs & \totaltwosigkeys & \intrakeyreuserecovered & \crosskeyreuserecovered & \singlesigrecovered & \zeroprefixrecovered & \zerosuffixrecovered & \commonprefixrecovered & \commonsuffixrecovered & \zerooffsetrecovered & \commonoffsetrecovered \\
    \bottomrule
    \end{tabular}
    \begin{tablenotes}[flushleft]
    \item[] \nocover{}~= attack not applied.
    \item[] \# Keys, \# Signatures, and \# Keys $\geq 2$ sig are per-(key,source) sums.
      Compromised-keys totals are distinct-key counts across sources and are therefore
      smaller than the sum of the column above.
    \end{tablenotes}
    \end{threeparttable}
\end{table*}

\subsection{Bitcoin}
\label{sec:applications:bitcoin}

Bitcoin uses \gls{ECDSA} and, since the 2021 Taproot update~\cite{bip0341}, Schnorr signatures~\cite{bip0340} over the \secp{256k1} curve to authenticate transactions on the blockchain. Each individual transaction contains at least one signature; multiple signatures may be used when combining multiple transactions into one (batching) or when multiple signatures are required to authorize a transaction in an m-of-n scheme (multisig). According to policy, \gls{ECDSA} signatures should be normalized to use the lesser of $(s, n-s)$, although non-normalized signatures are also accepted.

We implemented a Bitcoin signature extractor that scans the blockchain sequentially from a local \texttt{bitcoind} node and tracks all previous outputs needed to reconstruct the signed message hash for each input. It supports all relevant signing rules: legacy, SegWit~v0, and Taproot. To attribute each signature to a public key, the extractor tests candidate keys associated with the input and retains the one for which the signature verifies against the reconstructed message hash. This also captures signatures in non-standard scripts rather than only common script templates. For each successfully verified \gls{ECDSA} or Schnorr signature, it emits a tuple consisting of the public key~$Q$, $r$ (or $R$ for Schnorr), $s$, and the message hash. At block height \bitcoinblockheight{} (August 2026), we collected \bitcointotalsigsecdsa{} \gls{ECDSA} and \bitcointotalsigsschnorr{} Schnorr signatures from \bitcointotalkeys{} distinct keys.

\subsection{Ethereum}
\label{sec:application:eth}

Like Bitcoin, Ethereum uses \gls{ECDSA} over \secp{256k1} to sign individual transactions. Ethereum supports five transaction types---legacy, EIP-2930, EIP-1559, EIP-4844, and EIP-7702---each with a different internal structure and, consequently, a different signing payload. Ethereum transactions do not include the signer's public key, but provide sufficient information to recover it from the signature components $r$ and $s$ and the recovery parameter $v$ (or its parity equivalent for typed transactions). Analogous to Bitcoin, signatures may be normalized, which we account for as described in \cref{sec:methodology:bias_analysis}.

For this work, we collect every transaction signature in the history of Ethereum Mainnet. We run a local copy of the entire chain using Erigon.\footnote{\url{https://github.com/erigontech/erigon}, accessed: 2026-02-05} Our extractor processes each block in order and reconstructs the exact signing payload for every transaction, handling all five transaction types. It recovers the signer's public key from the signature and verifies it by checking that the derived address matches the transaction sender. EIP-7702 transactions may additionally contain signed authorizations, which we collect as separate signatures, including authorizations that had no on-chain effect, since their signatures can still reveal biased nonces. We store each signature as a (public key, $r$, $s$, message hash) tuple. In total, we collected \ethmainnettotalsigs{} \gls{ECDSA} signatures from \ethmainnettotalkeys{} distinct keys up to block height \ethereumblockheight{}, covering Ethereum Mainnet from genesis through August 2026.

\subsection{Solana}
\label{sec:applications:solana}

Solana is a high-throughput proof-of-stake blockchain that authenticates transactions using Ed25519 (\gls{EdDSA}) signatures. Each transaction carries one or more required-signer signatures over its message: the fee payer always signs, and additional accounts may also be required to sign. Thus, a single transaction may contain several signatures, each under a distinct account key. Validator vote transactions are ordinary transactions signed by a validator's authorized voter key, so consensus voting does not introduce a separate signature type but instead produces high-rate signing activity for a comparatively small set of validator keys. In addition to these transaction-level signatures, Solana's native Ed25519 program allows transactions to contain externally generated Ed25519 signatures in instruction data, for example, for oracle feeds, bridges, or application-level signing; the signing keys need not belong to on-chain accounts.

Due to the immense size of the blockchain (several hundred TB), our signature extractor obtains historical blocks from the Old Faithful archive~\cite{oldfaithful}, processing one epoch at a time. An epoch spans 432,000 slots (approximately 2--3 days). For each epoch, we download its CAR file, serve it locally, stream all available blocks slot by slot, and delete the archive after processing. The extractor collects every required-signer signature, including those from vote transactions, as well as every signature verified through the Ed25519 program. Each extracted signature is independently recomputed and verified against its exact reconstructed message before processing. We sample every hundredth epoch---0, 100, 200, \dots, 1000---to span Solana's lifetime from genesis to August 2026 while keeping the data volume tractable. Due to the extremely large number of vote transactions, we additionally limit collection to 1,000 signatures per key and epoch. In total, we collected \solanatotalsigs{} \gls{EdDSA} signatures from \solanatotalkeys{} distinct keys.

\subsection{Cardano}
\label{sec:applications:cardano}

Cardano is a proof-of-stake blockchain that uses Ed25519 signatures extensively for transaction authorization and block production. Transaction key witnesses authorize transactions by signing the transaction body hash, and a single transaction may contain several such witnesses, for example, when multiple keys are required by its inputs or native scripts. Block production involves additional signatures: each Shelley-era block header carries a Key Evolving Signature (KES), whose construction ultimately uses Ed25519 signatures, while the block producer's operational certificate is signed by its offline cold key. The Byron era analogously carries producer and heavyweight delegation signatures.

We collect all relevant Ed25519 signatures. Our extractor streams immutable blocks from a synced Cardano node and extracts six signature populations: Shelley+ transaction witnesses, Byron transaction witnesses, operational-certificate cold-key signatures, the leaf Ed25519 signatures recovered by descending the header's KES sum-tree, and Byron-era producer and delegation-certificate signatures. We verify every extracted signature against its exact reconstructed message before further processing. In total, we collected \cardanototalsigs{} \gls{EdDSA} signatures from \cardanototalkeys{} distinct keys up to slot \cardanoslots{} (August 2026).

\subsection{TLS}
\label{sec:applications:tls}

The \gls{TLS} protocol is widely used to protect the confidentiality and authenticity of data exchanged between clients and servers. \gls{TLS} supports \gls{ECDSA} for server authentication and, when mutual \gls{TLS} is used, client authentication. \gls{ECDSA} authentication requires a certificate containing an \gls{ECDSA} public key.

For this work, we collect \gls{ECDSA} handshake signatures from \gls{TLS}~1.2 and \gls{TLS}~1.3 servers on TCP port~443. We selected this port because it is commonly used for HTTPS and therefore provides a high likelihood of encountering responsive \gls{TLS} servers. As a source of domain names, we use the ICANN Centralized Zone Data Service (CZDS)\footnote{\url{https://czds.icann.org}, accessed: 2026-02-05}. To identify \gls{ECDSA}-capable servers, we perform an initial scan of all domain names using zgrab2 with non-\gls{ECDSA} cipher suites disabled and the \texttt{signature\_algorithms} extension restricted to \gls{ECDSA}. Additionally, we set \texttt{signature\_algorithms\_cert} to all supported signature algorithms to avoid rejecting \gls{ECDSA} certificates issued by non-\gls{ECDSA} certificate authorities. After the initial scan, we repeatedly connect to the identified servers to collect sufficient \gls{ECDSA} signatures for further analysis. Due to bandwidth constraints, we limit this collection to one quarter of the responsive servers identified in the initial scan. In total, we collected \tlstotalsigsecdsa{} signatures from \tlstotalkeysecdsa{} distinct keys in January 2026. For \tlstotaltwosigkeysecdsa{}~of these keys, we collected more than one signature.

\subsection{SSH}
\label{sec:applications:ssh}

The \gls{SSH} protocol uses digital signatures to authenticate servers at the transport layer~\cite{RFC4253}. Similarly, clients may use digital signatures in the SSH Authentication Protocol~\cite{RFC4252} to authenticate to the server. RFC~5656~\cite{RFC5656} standardizes the use of \gls{ECDSA} with named curves, most commonly \secp{256r1}, \secp{384r1}, and \secp{521r1}.

For this work, we collect \gls{ECDSA} server host-key signatures for these three curves. We first scan the IPv4 address space using zmap~\cite{USENIX:DurWusHal13} and zgrab2.\footnote{\url{https://github.com/zmap/zgrab2}, accessed: 2026-02-05} Since each server advertises its supported host-key algorithms during key exchange, we filter for servers supporting any \gls{ECDSA} host-key algorithm. We repeatedly connect to each identified server, spacing requests to minimize server load, and collect sufficient signatures for analysis. We perform two collection rounds to account for IP address changes and obtain sufficient samples despite the high connection error rate. In total, we collected \sshtotalsigsecdsa{} signatures from \sshtotalkeysecdsa{} distinct keys in October 2025. For \sshtotaltwosigkeysecdsa{}~of these keys, we collected more than one signature.

\subsection{DNSSEC}
\label{sec:applications:dnssec}

\gls{DNSSEC} is a set of protocols that provides origin authentication for DNS data~\cite{rfc9364}. Among other algorithms, \gls{DNSSEC} supports \gls{ECDSA} with \secp{256r1} (ECDSAP256SHA256) and \secp{384r1} (ECDSAP384SHA384), as well as \gls{EdDSA}. 

We use OpenINTEL's active forward-DNS measurements of the gTLD zones~\cite{van_rijswijk-deij_high-performance_2016}. The dataset contains daily snapshots from 2016 onward. We use one snapshot per week and pre-filter domains with at least one \gls{ECDSA} or \gls{EdDSA} RRSIG. We then cryptographically verify each signature and submit a (public key, $r$ (or $R$ for \gls{EdDSA}), $s$, message hash) tuple for all RR types except NSEC and NSEC3. We exclude these denial-of-existence records because they can involve on-demand signing and thus represent a different signing process from regular zone data. In total, we collected \dnssectotalkeys{} distinct public \gls{DNSSEC} keys and  \dnssectotalsigs{} signatures, of which \dnssectotalkeysecdsa{} are \gls{ECDSA} public keys with \dnssectotalsigsecdsa{} signatures and \dnssectotalkeyseddsa{} are \gls{EdDSA} public keys with \dnssectotalsigseddsa{} signatures.

\subsection{Excluded Applications}

We considered additional signature sources before selecting the \numsources{} sources analyzed in this work. We excluded several candidates due to resource cost or limited expected yield.

\paragraph{Ripple}

Breitner and Heninger include the Ripple blockchain in their study of biased nonces~\cite{FC:BreHen19}. However, collecting signatures from Ripple requires a node with full transaction history. As of January 2026, maintaining such a node requires 39~TB of fast storage~\cite{xprfullhistory}. We therefore excluded Ripple due to its substantial storage requirements.

\paragraph{Certificate Transparency}

Certificate Transparency (CT) logs provide a large, publicly accessible dataset of \gls{ECDSA} signatures issued by certificate authorities (CAs). However, they contain only CA-issued signatures, resulting in relatively few distinct signing keys. We confirmed this using Censys data~\cite{censys15}: the ten most common authority key identifiers account for over 96\% of all \gls{ECDSA} signatures in CT logs. Many of the remaining signatures appear to originate from private or test CAs, as indicated by their distinguished names. Given this strong concentration among a few keys, we excluded CT logs in favor of sources with greater expected key diversity.

\section{Findings}
\label{sec:findings}

\subsection{Overview}

From \totalsigs{}~signatures under \totalkeys{}~public keys, collected from \numspell{\numsources}~sources across \numspell{\numcurves}~curves, we recovered \totalrecovered{}~private keys: \ecdsarecovered{}~\gls{ECDSA}, \schnorrrecovered{}~Schnorr, and \eddsarecovered{}~\gls{EdDSA}. We present the recoveries grouped by recovery mechanism: nonce reuse (intra- and cross-key) recovered \reuserecovered{}~keys (\cref{sec:findings:reuse}), single-signature breaks recovered \singlesigrecovered{} (\cref{sec:findings:singlesig}), and lattice attacks on biased nonces recovered \hnprecovered{} (\cref{sec:findings:lattice}). Finally, we describe effects that cut across sources (\cref{sec:findings:cross}).

The consequence of a recovery depends on the source and, for the two Ed25519 chains, on the key's on-chain role. On Bitcoin and Ethereum, recovered keys are spending keys and permit transfer of all funds they control, including non-native assets such as ERC-20 tokens. The same holds for most recovered Solana and Cardano keys, although a small number of the Cardano keys are instead stake or governance keys, whose recovery permits withdrawing staking rewards or casting the holder's on-chain votes. At the cutoffs, the recovered blockchain keys controlled \$\totalfundsusd{} in total on-chain value. In DNSSEC, a recovered key permits the forgery of valid signatures over the corresponding zone data; in TLS and SSH, it is a long-term authentication key, enabling server impersonation and potentially meddler-in-the-middle attacks. We describe each bias by its size, position (prefix, suffix, or interior offset), and type (zero or common), following \cref{sec:methodology}, and use \cref{tab:signature_sources} throughout.

\subsection{Characterizing Recovered Keys}
\label{sec:findings:characterization}

Recovering a weak nonce yields the private key (\cref{sec:methodology}), which we verify against the corresponding public key. From the private key, we reconstruct the nonce of every signature we collected under that key by inverting the signing relation, using only published values and the recovered key.

We then automatically characterize each key's nonce bias by its type, position, and size. A recovery establishes only that an exploitable bias exists; deriving its shape from the reconstructed nonces makes the characterization independent of the attack configuration that recovered the key. We additionally review each characterization manually and consider its temporal distribution to identify plausible groupings, since the same bias across many independent keys suggests a common faulty implementation rather than isolated misuse.

We further search the nonces for structure indicative of their generation, including derivation from the private key, public key, or message hash, as well as cryptographic constructions over these values, such as deterministic RFC~6979 nonces and flawed variants. For keys controlling on-chain assets, we measure the value at risk at a fixed cutoff by reconstructing each balance from its full transaction history and reconciling it with a full, locally hosted node.

\subsection{Nonce Reuse}
\label{sec:findings:reuse}

Nonce reuse recovered \reuserecovered{}~keys, by far the largest share. Almost all of these recoveries result from cross-key reuse, which we observed predominantly on the \gls{EdDSA}-based blockchains: \cardanobrokenkeysxkey{}~Cardano and \solanabrokenkeysxkey{}~Solana keys. Cross-key nonce reuse also enabled recovery of \bitcoinecdsabrokenkeysxkey{}~Bitcoin keys, \dnssececdsabrokenkeysxkey{}~DNSSEC keys, and \ethmainnetbrokenkeysxkey{}~Ethereum keys.

In Cardano, the reuse is not a single collision but a dense web: it spans \cardanoxkeyclusters{}~connected clusters containing \cardanoxkeytotal{}~keys in total. \cardanocyclicclusters{}~of these clusters are cyclic and therefore solvable, affecting at least \cardanowallets{}~wallets, as inferred from stake addresses associated with the recovered keys. Each nonce was used in only one transaction, so reuse occurs only among that transaction's co-signers. \cardanosinglesigpct{}\% of the recovered keys signed only once; a cycle closes only when the same two keys co-sign a second transaction, as happens for the few recurring addresses, and solving it reveals nonces that subsequently recover every other key from its single signature. The concentration of affected keys (\cardanowalletstopeightpct{}\% in \cardanowalletstopeight{} wallets) suggests that the pattern originates from custodial services that hold recurring signing keys while collecting funds from one-off deposit addresses. Most cross-key nonce reuse stopped synchronously in March~2025, with only a fraction continuing until August~2025. At least 9{,}909 recovered keys continued signing after the reuse stopped. As of \forensicsdate{}, the recovered keys control only negligible funds, although \cardanofundsunrecovered{}~ADA remains under keys that are one shared nonce short of recovery.

In Solana, we observe the same failure pattern: \solanaxkeytotal{}~keys form \solanaxkeyclusters{}~cross-key reuse groups, of which we recover \solanaxkeybroken{}. In all cases, two keys reused one nonce within a single transaction---one paying the transaction fee and one sending the funds---so a cycle closes only when the same pair co-signs a second transaction. The recurring key is the fee payer, while the recovered keys are overwhelmingly senders. Shared nonces were used from \solanareusefirstdate{} to \solanareuselastdate{}.

Unlike Cardano, we find evidence of exploitation of cross-key nonce reuse on Solana. We sample two groups of \solanasweeptestn{}~keys each, matched by signer and behavior: recoverable keys and not-yet-recoverable keys from the reuse groups. \solanasweeptestrecoverablepct{}\% of the recoverable group made their final transaction in June~2026, compared with \solanasweeptestunrecoverablepct{}\% of the other group. Despite being only one shared nonce short of recovery and holding \solanaresidualfunds{}~SOL, the non-recoverable keys were not emptied. The sweep therefore follows exactly the boundary between derivable and non-derivable keys. Distinguishing the two requires cycle analysis, suggesting that whoever emptied the keys had performed such an analysis.

In DNSSEC, we recovered \dnssecxkeybroken~of the \dnssecxkeytotal~\gls{ECDSA} \secp{256r1} keys involved in cross-key nonce reuse. The keys form \dnssecxkeyclusters~clusters that share nonces across keys, affecting 410 zones. One cluster dominates, comprising 691~\gls{ZSK}s across 352~zones and using 1{,}520 random-looking nonces in 78{,}891 signatures. This cluster may belong to a single entity providing \gls{DNSSEC} services to multiple zones; 25 of these zones remain exploitable today. We observe nonce reuse from September~2018 through October~2024.

A further \intrakeyreuserecovered{}~keys produced multiple signatures with the same nonce, allowing immediate key recovery. On Bitcoin, \bitcoinecdsabrokenkeysreuse{}~keys reuse nonces, in some cases systematically. The most frequently reused value is $(n-1)/2$, appearing in over 2.4~million signatures under 1{,}965~keys, only about 25{,}000 more signatures than reported in~\cite{FC:BreHen19}. This suggests that its use has become rare in recent years. Many other nonces are plainly hand-chosen: the constants \texttt{1337} and \texttt{123456789}, the value \texttt{0xffffdebacdfedf7200} taken from the PHP GMP documentation~\cite{php_gmp_init}, and fixed byte patterns such as \texttt{0x0101\dots01} and \texttt{0x5555\dots55}. We observe similar nonces in Ethereum. There, \ethmainnetbrokenkeysreuse{}~keys reuse nonces, often small values or literal text: the nonce \texttt{1} recurs across 23~keys, one key signs with both \texttt{100000} and \texttt{555555555}, and several nonces encode ASCII strings such as \texttt{"test1"}.

The \numspell{\tlsbrokenkeysreuse} TLS keys and the single SSH duplicate-nonce key each repeated a fixed, random-looking nonce across two signatures.

\subsection{Single-Signature Breaks}
\label{sec:findings:singlesig}

A sufficiently weak nonce exposes a key from a single signature. \knownnoncerecovered{}~keys used a nonce derivable from public data, and \smallnoncerecovered{}~used a nonce of at most 32 bits.

The dominant case is $k=h$, where the nonce is set to the message hash, affecting \keqhrecovered{}~keys. Almost all are on Cardano (\cardanobrokenkeyskeqh{}), where a single \gls{EdDSA} implementation derived the nonce as $\mathrm{SHA512}(m) \bmod \ell$---hashing only the message and omitting the secret prefix required by \gls{EdDSA}---across \cardanobadsigskeqh{}~signatures; this cluster correlates with the disclosed SecondFi incident~\cite{cardano-blogpost,secondfi_incident}. The only non-Cardano instance is a Bitcoin key whose \gls{ECDSA} nonce directly equals the signed message hash.

A further \numspell{\keqdrecovered}~keys used the private key itself as the nonce ($k=d$): two DNSSEC keys, one Ethereum key, and one Bitcoin key in negated form ($k=n-d$). No key used a public-key coordinate as its nonce. Some small nonces overlap with nonce-reuse cases, but \smallnonceonly{} out of \smallnoncerecovered{} keys were recovered solely due to the small nonces.

\subsection{Biased Nonces}
\label{sec:findings:lattice}

\begin{figure*}[t]
  \centering
  \includegraphics[width=.8\linewidth]{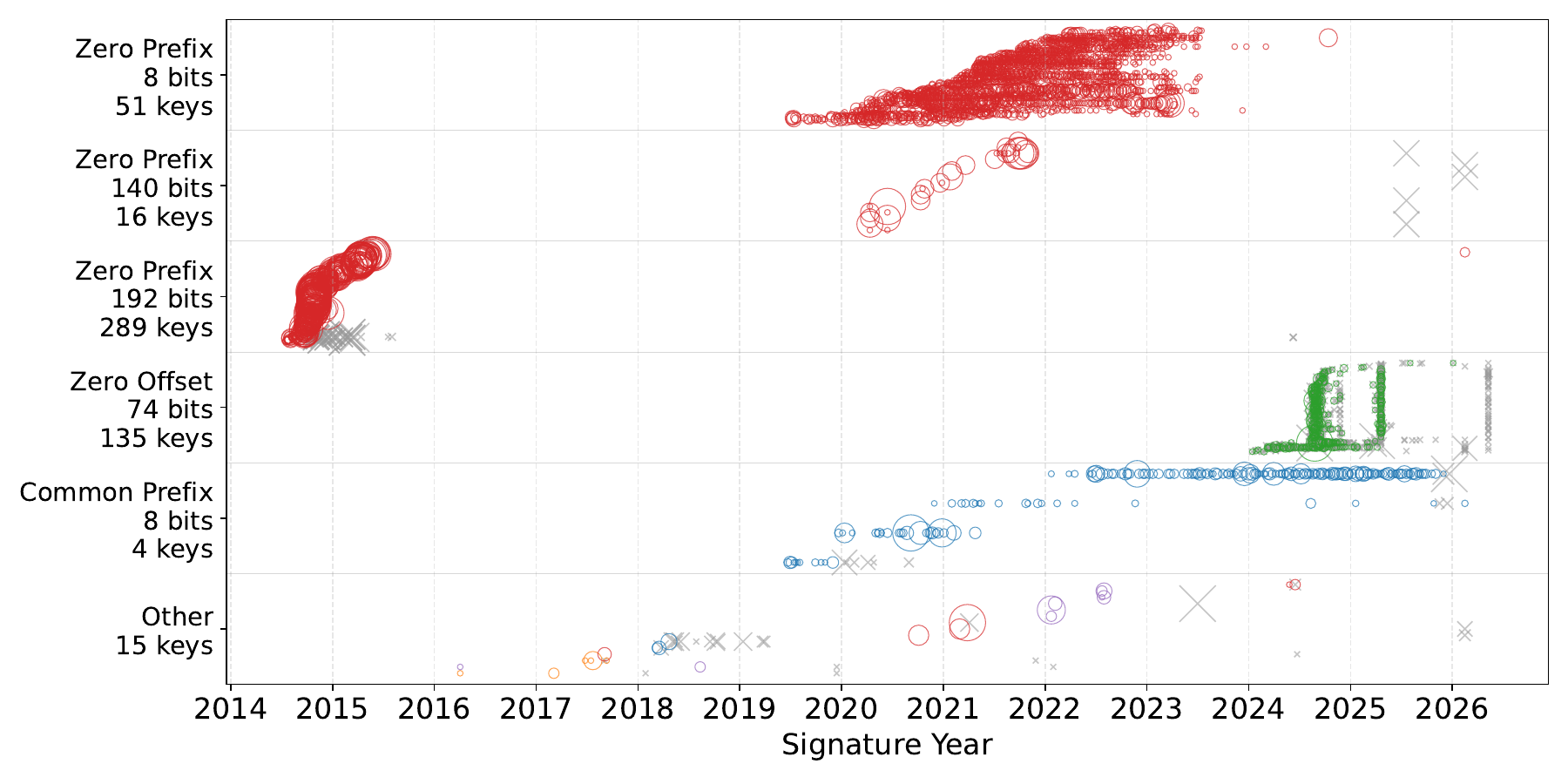}
  \caption{Temporal distribution of Bitcoin signatures generated by keys recovered through nonce bias. Each public key occupies a distinct position on the $y$-axis. Larger circles indicate more signatures in a given week, while crosses denote unbiased signatures. Colors distinguish bias classes.}
  \label{fig:biases_bitcoin}
\end{figure*}

\begin{figure*}[t]
  \centering
  \includegraphics[width=.8\linewidth]{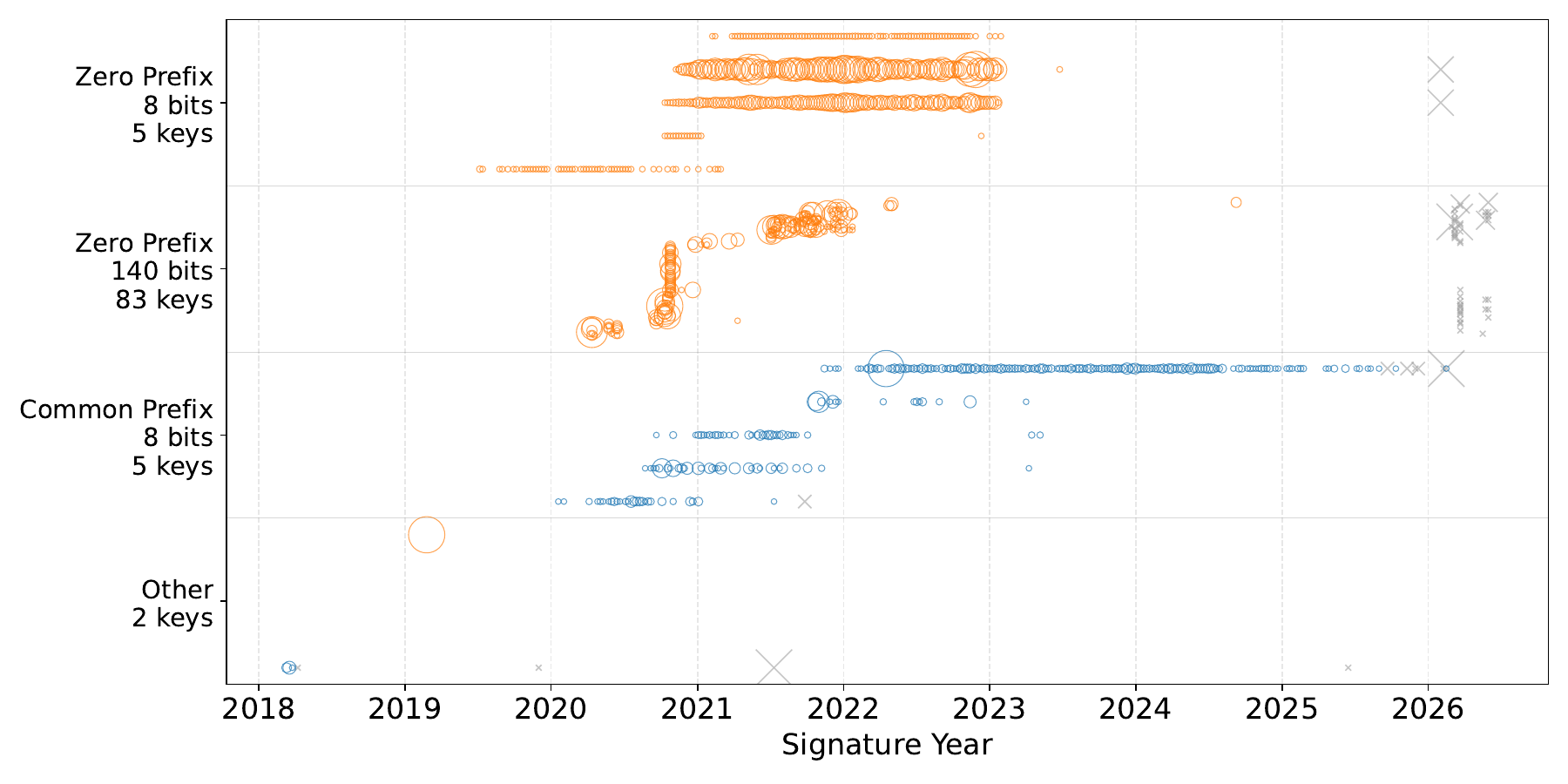}
  \caption{Temporal distribution of Ethereum signatures generated by keys recovered through nonce bias. Each public key occupies a distinct position on the $y$-axis. Larger circles indicate more signatures in a given week, while crosses denote unbiased signatures. Colors distinguish bias classes.}
  \label{fig:biases_ethereum}
\end{figure*}

The lattice attacks recovered \hnprecovered{}~keys from biased nonces, mostly due to zero prefixes. In Bitcoin, the smallest zero prefix is 8~bits, found in 5{,}613~signatures generated by 51~keys. For 289~keys, we discovered a 192-bit zero prefix, presumably corresponding to the 64-bit nonces that Breitner and Heninger~\cite{FC:BreHen19} attributed to a bug in the \texttt{bitcore} library. In Ethereum, 83~keys could be recovered due to a 140-bit zero prefix and 5~keys due to an 8-bit one. \cref{fig:biases_bitcoin,fig:biases_ethereum} place these findings in time; each shows persistent groups of biased signatures alongside sporadic one-off biases.

\paragraph{Concatenation Nonces}

For six keys---five Bitcoin and one Ethereum---the nonce concatenates fragments of the private key~$d$, public key~$Q$, group order~$n$, and message hash~$h$, indicating a faulty implementation or flawed attempt at deterministic nonce generation. Three construct it from the low 128~bits of $d$, the high 64~bits of the public-key $y$-coordinate, and the high 64~bits of $h$; another combines the high halves of $h$ and $n$; the remaining two use private keys as small as $d=11$ and $d=24$, and their nonces embed the low 128~bits of $n$. In all cases, the constant components result in a fixed common prefix or suffix.

\paragraph{Interior-Offset Nonces}

For \bitcoinecdsabrokenkeysehnp{}~Bitcoin keys, the nonce is $k=r\cdot 2^{204}+C$: an unstructured 52-bit value $r$ in the top bits, 72~zero bits, and the 129-bit constant $C=2^{256}-n$ in the low bits, where $n$ is the order of \secp{256k1}. Roughly half of the nonces replace $C$ with $2C$ or $0$. Seven keys with few signatures could also be classified as having a 204-bit common suffix, since $C$ does not vary. The zero run lies in the interior, forming an offset bias that we attack with \gls{EHNP}.

Unexpectedly, this structure also allows recovery with the standard zero-suffix attack, which multiplies each sample by $2^{-l}\bmod n$. Taking $l=204$ and using $C\equiv2^{256}\pmod n$ gives $k\cdot2^{-204}\equiv r+2^{52}\pmod n$, a value below $2^{53}$---equivalent to a zero prefix of over 200~bits recoverable by the standard attack.

\paragraph{Taproot Schnorr}

Bitcoin's Taproot Schnorr signatures form the largest single group of biased signatures: \bitcoinschnorrbrokenkeyshnp~keys with a 6-bit zero suffix, recoverable from about \sixbitneededsigs{}~signatures each, across \bitcoinschnorrbadsigshnp{}~biased signatures since 2022. This is especially notable because BIP340 specifies deterministic nonce generation, which should prevent such a systematic bias.

\paragraph{Common-Value Biases}

Some biases fix an unknown but constant value rather than zero. Four Bitcoin and five Ethereum keys exhibit a fixed nonzero top byte (an 8-bit common prefix), while three SSH keys share the 32-bit suffix \texttt{f27871c6}, the byte-swapped SHA-256 round constant \texttt{0xc67178f2}. These exact fixed suffixes in SSH keys were previously reported by Breitner and Heninger~\cite{FC:BreHen19}. Because the servers were offline during their evaluation, they could not identify the implementation. The servers have since come back online and were included in our scan. Their banners identify them as OpenSSH~7.8.

\subsection{Cross-Cutting Observations}
\label{sec:findings:cross}

\crosssourcekeys{}~public keys contribute signatures to more than one source. In almost all cases (\bitcoinethmainnetcrosssourcekeys), the same \secp{256k1} key is reused on Bitcoin and Ethereum. We recover \crosssourcebroken{} of these keys, four only after pooling signatures from both sources.

Finally, \bitcoinschnorrbrokenkeyswindow{}~of the \hnprecovered{}~lattice recoveries succeed only with a stepped scanning window: the keys' oldest signatures are unbiased, and the vulnerability appears only in a later window.
\section{Related Work}
\label{sec:related_work}

\begin{table*}[t]
    \caption{Comparison with prior work on nonce-generation failures in real-world signature implementations. Marks denote \markfull~applied with vulnerable nonces found, \markhalf~applied with none found, and \markempty~not covered; recovering a nonce immediately reveals the private key; n/r indicates that the source does not report the value. We also include preprints and conference talks that report analyses of real-world signatures. For artifacts, \artyes~denotes released code and \artno~no released code.}
    \label{tab:comparison}
    \scriptsize
    \centering
    \begin{threeparttable}
    \setlength{\tabcolsep}{3pt}
    \newcolumntype{L}[1]{>{\raggedright\arraybackslash}p{#1}}
    \begin{tabular}{@{}L{2.8cm} L{3.5cm} L{1.0cm} r@{\hspace{7pt}}cc cc c@{\hspace{7pt}}ccccc@{\hspace{7pt}}cccc@{\hspace{7pt}}c r c@{}}
    \toprule
    & & & & \multicolumn{2}{c}{ECDSA} & & & & \multicolumn{5}{c}{Non-lattice attacks} & \multicolumn{4}{c}{Lattice attacks} & & & \\
    \cmidrule(lr){5-6}\cmidrule(lr){10-14}\cmidrule(lr){15-18}
    Work & \makecell[bl]{Ecosystems analyzed for\\nonce-generation failures} & Cutoff & \#\,Analyzed Sigs.
      & \ch{\secp{256k1}} & \ch{NIST P-curves} & \ch{BIP340} & \ch{EdDSA} & \ch{DSA}
      & \ch{Reuse} & \ch{Cross-key} & \ch{Cross-source} & \ch{Single Signature} & \ch{Algebraic Relation}
      & \ch{Prefix/Suffix} & \ch{Unknown Pos.} & \ch{Sub-barrier} & \ch{Stepping Window}
      & \ch{\makecell[l]{Minimal Bias Bits\\(Curve Size)}} & \chr{Recovered Keys} & \ch{Artifacts Published\tnote{1}} \\
    \midrule
    Heninger et al.~\cite{USENIX:HDWH12} & TLS certs, SSH & \pwhdwhcutoff{} & \pwhdwhsigs{}
      & \markempty & \markempty & \markempty & \markempty
      & \markfull & \markfull & \markempty & \markempty & \markempty & \markempty
      & \markempty & \markempty & \markempty & \markempty
      & \nocover{} & \pwhdwhkeys{} & \artyes \\
    Bos et al.~\cite{FC:BHHMNW14} & BTC, SSH & \pwboscutoff{} & \pwbossigs{}
      & \markfull & \markhalf & \markempty & \markempty
      & \markempty & \markfull & \markempty & \markempty & \markhalf & \markempty
      & \markempty & \markempty & \markempty & \markempty
      & \nocover{} & \pwboskeys{} & \artno \\
    Courtois et al.~\cite{EPRINT:CouEmiVal14} & BTC & \pwcourtoiscutoff{} & \pwcourtoissigs{}
      & \markfull & \markempty & \markempty & \markempty
      & \markempty & \markfull & \markhalf & \markempty & \markempty & \markempty
      & \markempty & \markempty & \markempty & \markempty
      & \nocover{} & \pwcourtoiskeys{} & \artno \\
    Valsorda~\cite{HITB:Val14} & BTC & \pwvalsordacutoff{} & \pwvalsordasigs{}
      & \markfull & \markempty & \markempty & \markempty
      & \markempty & \markfull & \markempty & \markempty & \markempty & \markempty
      & \markempty & \markempty & \markempty & \markempty
      & \nocover{} & \pwvalsordakeys{} & \artyes \\
    Böck~\cite{cryptoeprint:2015/262} & PGP keyservers & \pwboeckcutoff{} & \pwboecksigs{}
      & \markempty & \markempty & \markempty & \markempty
      & \markfull & \markfull & \markempty & \markempty & \markhalf & \markempty
      & \markempty & \markempty & \markempty & \markempty
      & \nocover{} & \pwboeckkeys{} & \artyes \\
    Castellucci \& Valsorda~\cite{HOPE:CasVal16} & BTC & \pwsbmcutoff{} & \pwsbmsigs{}
      & \markfull & \markempty & \markempty & \markempty
      & \markempty & \markfull & \markfull & \markempty & \markfull & \markhalf
      & \markempty & \markempty & \markempty & \markempty
      & \nocover{} & \pwsbmkeys{} & \artyes \\
    Brengel \& Rossow~\cite{RAID:BreRos18} & BTC (P2PKH) & \pwbrengelcutoff{} & \pwbrengelsigs{}
      & \markfull & \markempty & \markempty & \markempty
      & \markempty & \markfull & \markfull & \markempty & \markhalf & \markempty
      & \markempty & \markempty & \markempty & \markempty
      & \nocover{} & \pwbrengelkeys{} & \artno \\
    Breitner \& Heninger~\cite{FC:BreHen19} & BTC, ETH, XRP, TLS, SSH & \pwbreitnercutoff{} & \pwbreitnersigs{}
      & \markfull & \markfull & \markempty & \markempty
      & \markfull & \markfull & \markempty & \markempty & \markfull & \markempty
      & \markfull & \markempty & \markempty & \markempty
      & \pwbreitnerbits{}\tnote{$\dagger$}& \pwbreitnerkeys{}\tnote{2} & \artyes \\
    Rowe et al.~\cite{AFRICACRYPT:RowBreHen23} & BTC & \pwrowecutoff{} & \pwrowesigs{}
      & \markfull & \markempty & \markempty & \markempty
      & \markempty & \markempty & \markempty & \markempty & \markfull & \markempty
      & \markempty & \markempty & \markfull & \markempty
      & \nocover{} & \pwrowekeys{} & \artno \\
    Macchetti~\cite{EPRINT:Macchetti23} & BTC, ETH, TLS & \pwmacchetticutoff{} & \pwmacchettisigs{}
      & \markfull & \markempty & \markempty & \markempty
      & \markempty & \markfull & \markempty & \markempty & \markempty & \markhalf
      & \markempty & \markempty & \markempty & \markempty
      & \nocover{} & \pwmacchettikeys{} & \artyes \\
    Bäumer et al.~\cite{CCS:BBRSS25} & SSH clients\tnote{3} & \pwbaeumercutoff{} & \pwbaeumersigs{}
      & \markempty & \markfull & \markempty & \markhalf
      & \markhalf & \markempty & \markempty & \markempty & \markempty & \markempty
      & \markfull & \markempty & \markfull & \markempty
      & \pwbaeumerbits{}& \pwbaeumerkeys{} & \artyes \\
    Jacquot \& Donnet~\cite{FC:JacDon26} & BTC, ETH, BCH, LTC,\newline DOGE, DASH & \pwjacquotcutoff{} & \pwjacquotsigs{}
      & \markfull & \markempty & \markempty & \markempty
      & \markempty & \markfull & \markfull & \markfull & \markempty & \markempty
      & \markempty & \markempty & \markempty & \markempty
      & \nocover{} & \pwjacquotkeys{} & \artyes \\
    \addlinespace[1.5pt]
    \multicolumn{4}{@{}l}{\emph{Sum of prior works applying the technique (total: 12)}~}
      & 9 & 3 & 0 & 1 & 4 & 10 & 4 & 1 & 6 & 2 & 2 & 0 & 2 & 0
      & \multicolumn{3}{c}{} \\
    \midrule
    \textbf{This work} & BTC, ETH, Solana, Cardano, TLS, SSH, DNSSEC & \ourcutoff{} & \totalsigs{}
      & \markfull & \markfull & \markfull & \markfull
      & \markempty & \markfull & \markfull & \markfull & \markfull & \markempty
      & \markfull & \markfull & \markempty & \markfull
      & \ourminbiasbits{}& \totalrecovered{} & \artyes \\
    \bottomrule
    \end{tabular}
    \begin{tablenotes}[flushleft]\scriptsize
        \item[1] Scope of the release varies between works.
        \item[2] Sum of their per-dataset counts, not deduplicated across datasets; they report no total.
        \item[3] Client signatures are unobservable in the wild, so theirs are lab-elicited; their SSH public-key analysis is out of scope here.
        \item[$\dagger$] Smallest bias they \emph{searched for}; their lowest actual recovery was from \pwbreitnerminrecovered{} bits.
    \end{tablenotes}
    \end{threeparttable}
\end{table*}

\paragraph{Theoretical Foundations}

The theoretical underpinning for most \gls{ECDSA} key recovery attacks is the \acrfull{HNP}, introduced by Boneh and Venkatesan~\cite{C:BonVen96}, who showed that computing the most significant bits of secret keys in Diffie-Hellman is as hard as computing the key itself. Howgrave-Graham and Smart~\cite{DCC:HowSma01} first applied lattice techniques to attack DSA given partial ephemeral key bits, and Nguyen~\cite{Nguyen2001} subsequently connected the \gls{HNP} to lattice attacks on DSA. Nguyen and Shparlinski~\cite{DCC:NguShp03} extended these results to \gls{ECDSA}, proving that approximately $\log^{0.5} q$ consecutive nonce bits suffice for key recovery. Hlav\'{a}\v{c} and Rosa~\cite{SAC:HlaRos06} formulated the \gls{EHNP}, generalizing the \gls{HNP} to non-contiguous leaked bit positions. Faug\`{e}re, Goyet, and Renault~\cite{SAC:FauGoyRen12}  broadened the attack surface further by exploiting implicit information where ephemeral keys share unknown bits.

\paragraph{Nonce Reuse}

The most straightforward \gls{ECDSA} attack exploits nonce reuse, which trivially reveals the private key from two signatures. Heninger et al.~\cite{USENIX:HDWH12} conducted the first Internet-scale survey of \gls{TLS} and \gls{SSH} keys, revealing widespread weak key generation and recovering DSA private keys from insufficient signature randomness. Bos et al.~\cite{FC:BHHMNW14} performed an analogous study for elliptic curve deployments across Bitcoin, \gls{SSH}, \gls{TLS}, and the Austrian e-ID card.  In the cryptocurrency domain, Courtois, Emirdag, and Valsorda~\cite{EPRINT:CouEmiVal14} demonstrated combination attacks on Bitcoin HD wallets exploiting poor randomness, and Brengel and Rossow~\cite{RAID:BreRos18} systematically scanned the Bitcoin blockchain for nonce reuse, finding exploitable duplicate $r$ values that at some time before their publication held a collective value of over 412~BTC. Most recently, Jacquot and Donnet~\cite{FC:JacDon26} presented the first cross-blockchain nonce reuse analysis, recovering 3,620 private keys across six cryptocurrencies.

\paragraph{Lattice Attacks on ECDSA}

A series of works has progressively reduced the amount of nonce information required for lattice-based key recovery. Goudarzi, Rivain, and Vergnaud~\cite{SAC:GouRivVer16} extended the Howgrave-Graham and Smart attack to blinded scalar multiplication, and Breitner and Heninger~\cite{FC:BreHen19} recovered hundreds of Bitcoin private keys from biased nonces observed on public blockchains. When the side channel reveals discrete bits from wNAF traces, the \gls{EHNP} formulation becomes essential: Fan, Wang, and Chen~\cite{CCS:FanWanChe16} recovered the key from as few as 4 signatures; De Micheli, Piau, and Pierrot~\cite{AFRICACRYPT:DeMPiaPie20} from 3; and---after further lattice improvements by Li, Fan, and Lu~\cite{INSCRYPT:LiFanLu21} and Cao et al.~\cite{ACISP:CPCL22}---Tang and Fan~\cite{ACISP:TanFan25} achieved recovery from two signatures.

A fundamental limitation of classical lattice reduction is the ``lattice barrier'': standard algorithms become infeasible as the number of leaked bits decreases. Albrecht and Heninger~\cite{EC:AlbHen21} broke this barrier by augmenting lattice problems with a predicate distinguishing the target vector. Subsequent work improved the predicate-based approach~\cite{TCHES:XDWL23}, introduced exhaustive search over secret key bits~\cite{TCHES:SETA22}, and bridged the gap to Fourier analysis-based methods~\cite{AC:GWHH24}, collectively pushing practical lattice attacks down to single-bit nonce leakage.

The nonce information exploited by these attacks is typically obtained through side channels. Timing-based attacks~\cite{C:Kocher96} have been applied to OpenSSL and other cryptographic libraries~\cite{ESORICS:BruTuv11, TCHES:JSSS20}, Intel Hyper-Threading~\cite{SP:ABHGT19}, and TPM~2.0 devices~\cite{USENIX:MSEH20}. Cache-based attacks using techniques such as Flush+Reload have targeted OpenSSL~\cite{AC:BruHak09,CHES:BPSY14,RSA:vdPSmaYar15,CCS:FanWanChe16}, SGX enclaves~\cite{TCHES:DDEGHM18}, and hardware-backed keystores~\cite{TCHES:Ryan18, CCS:Ryan19}, while systematic analyses have revealed subtle leakage in big number implementations~\cite{USENIX:WSBS20} and key parsing routines~\cite{USENIX:GHTGAB20}. Electromagnetic and power side channels extend the threat to mobile and embedded platforms~\cite{AC:AFGKTZ14,CCS:GPPTY16,RSA:BFMT16,EUROSP:AYWSZGYP21}. Rowe, Breitner, and Heninger~\cite{AFRICACRYPT:RowBreHen23} discovered a novel class of vulnerable Bitcoin nonces enabling single-signature key recovery. Bäumer et al.~\cite{CCS:BBRSS25} discovered that the biased deterministic nonce generation of a popular \gls{SSH} client enabled key recovery from 58~signatures for the \secp{521p1} curve.

\section{Mitigation}

Breitner and Heninger~\cite{FC:BreHen19} recommend deterministic nonce generation, as specified in RFC~6979~\cite{rfc6979}, to prevent biased nonces. This highlights the brittleness of \gls{ECDSA}: each signature requires a fresh, unpredictable nonce. Our study uncovers similar failures that would have been prevented by deterministic nonce generation. However, we cannot measure the deployment of deterministic nonce generation without access to the corresponding private keys, since signatures produced with correctly generated deterministic nonces are indistinguishable from those produced with random nonces. Using signature algorithms such as \gls{EdDSA}~\cite{CHES:BDLSY11}, which specify deterministic nonce generation, reduces this risk but would require breaking changes to the relevant standards.

Notably, the Taproot implementation of Schnorr signing in Bitcoin~\cite{bip0340,bip0341} derives nonces from the secret key and the message, optionally incorporating auxiliary randomness, thereby reducing the risk of biases caused by failures of the random-number generator. Biases resulting from implementation errors remain possible. For example, a recent vulnerability in the \putty \gls{SSH} client~\cite{CCS:BBRSS25,CVE-2024-31497} generated a nonce from a 512-bit hash for the \secp{521r1} curve, which requires a 521-bit nonce. The missing 9 bits were effectively fixed to zero, introducing a significant bias.

Our study uncovered several keys that used a mix of biased and unbiased nonces, suggesting that the faulty nonce generation was corrected at some point. One possible explanation for such intermittent biases is that nonces were derived from unintended memory contents, for example, through out-of-bounds reads of adjacent memory, rather than from properly generated randomness.

We recommend that implementers monitor nonce generation in their software and measure its statistical properties as part of their \gls{CI} pipelines.

\subsection{Disclosure}
\label{sec:disclosure}

Pseudonymity is a core feature of cryptocurrencies, which complicates responsible disclosure. In prior studies, this issue was less pronounced because the affected wallets typically had low or zero balances, plausibly because attackers had already exploited the vulnerability and transferred the funds. In contrast, our analysis is the first to recover private keys for wallets holding substantial balances, totaling millions of USD. Preventing theft requires moving these funds to non-vulnerable wallets, which raises a fundamental disclosure challenge: how can the rightful wallet owners be identified and notified?

\paragraph{Identifying and Contacting the Owners}

Wallets are pseudonymous, but their addresses may still be linked to identifiable entities, for example, when published on websites that are indexed by search engines. We searched Google for each vulnerable wallet address holding substantial funds and manually investigated any results for information that could support responsible disclosure. Using this approach, we linked three affected wallet addresses to cryptocurrency exchanges and contacted the respective operators through their public bug bounty or vulnerability disclosure channels.

Two of these addresses are associated with a major cryptocurrency exchange. We reported the corresponding vulnerabilities through its bug bounty program; the reports were closed as duplicates, while the affected funds remained in the vulnerable wallets at the time of writing. In the third case, the entity we initially identified disavowed ownership of the affected wallet but was a close business partner of the actual owner and provided us with their contact information, enabling us to complete the disclosure. This case illustrates both the uncertainty of attributing pseudonymous wallets through public information and the potential value of indirect attribution for responsible disclosure.

While this method may work in specific cases, such as organizations accepting cryptocurrency donations or cryptocurrency exchanges publicly documenting their wallet addresses, it fails for owners who do not publicly expose their addresses. Moreover, this disclosure process requires substantial manual effort and does not scale to large numbers of vulnerable wallets.

\paragraph{Seize Funds and Wait for the Rightful Owners to Claim Them}

Another approach to safeguarding the funds would be to transfer them to a trustee-controlled wallet. The trustee could then publicly disclose the wallet address and wait for the rightful owners to make contact and reclaim the funds. This approach has several serious drawbacks. Depending on the applicable jurisdiction, such a transfer could itself be unlawful. Moreover, possession of the private key is generally the only cryptographic proof of control over a wallet, making it difficult to distinguish the rightful owner from an attacker who has recovered the same key by exploiting the vulnerable nonce. Finally, the funds may participate in automated processes that could fail if they are moved, with potentially unknown consequences.

A weaker variant would transfer only a minimal amount rather than the wallet's entire balance. An owner noticing the unexpected transaction might then contact the trustee and learn about the vulnerability.

We consider this option non-viable and have never performed any transaction using the compromised keys.

\paragraph{Publicly Posting Affected Wallets}

Finally, we could publicly disclose the affected wallet addresses in the hope that their owners become aware of the vulnerability. However, we consider it unlikely that the rightful owners would learn of the disclosure before attackers could use the list to exploit the vulnerable nonces and steal the funds. We therefore conclude that publicly disclosing the affected wallet addresses would likely do more harm than good.

For \gls{SSH}, we mapped the affected servers' IP addresses to their corresponding \glspl{AS} and contacted the associated organizations through their security contacts. Unfortunately, we received no response. For \gls{TLS}, one affected domain was flagged as malicious by Google Safe Browsing, so we decided not to pursue disclosure. The other two domains are hosted by cloud providers. For one, WHOIS data is redacted under GDPR, preventing us from identifying a contact. For the other, WHOIS directs inquiries through the cloud provider's forwarding service, which we used to contact the domain owner, but we ultimately did not receive a response either. For \gls{DNSSEC}, all currently affected zones resolved to a single managed-DNS operator. We initiated disclosure to the operator through its published security contact.
\section{Discussion}

We find it concerning that many biased nonces in blockchain signatures were generated \emph{after} Breitner and Heninger's large-scale analysis was published. This suggests that, despite increased academic awareness, biased nonce generation persists in practice. While our data do not allow us to identify the root causes, this persistence highlights the difficulty of translating well-known cryptographic weaknesses into measurable improvements in deployed systems. We hope that this work and future research will help raise awareness and encourage more reliable prevention of these failures.

Our findings also show that specifying deterministic nonce generation is not sufficient on its own to prevent nonce-related failures. Some of the most notable findings occur in schemes that explicitly specify nonce derivation from secret data and the message---and thus avoid reliance on fresh per-signature randomness---including Ed25519 and BIP340 Schnorr. In these cases, the root cause appears to be incorrect implementation of the prescribed construction rather than insufficient randomness: for example, one Ed25519 implementation omitted the secret prefix and derived the nonce solely from the message, while a large group of Taproot signatures exhibits a systematic 6-bit bias despite BIP340's specified nonce derivation. Deterministic generation, therefore, eliminates an important source of failure---the generation of fresh random nonces---but does not eliminate the need to implement and test nonce derivation carefully.

\subsection{Limitations}

\paragraph{Temporal Window Restrictions}

Our attacks operate on bounded temporal windows whose choice depends on the source. For TLS and SSH, our data covers only a single collection period, so we analyze the signatures without temporal windowing. For DNSSEC and Solana, we use only the oldest available signatures. For Bitcoin ECDSA and Ethereum, we restrict the stepping-window analysis due to resource constraints, while for Bitcoin Schnorr and Cardano, we use disjoint stepping windows over each key’s ordered signatures.

Both strategies share the same blind spot: they can recover only biases that form a contiguous run of signatures dense enough to fill a single window. A temporally sparse bias, i.e., one that appears and disappears over a key's lifetime, is diluted by full-entropy nonces within the window, making the resulting lattice instance unsolvable. The stepping-window approach has an additional mechanical failure mode: because the batches are disjoint, a contiguous run of biased signatures that straddles a window boundary is split across two instances and may be missed in both, even though it would be recoverable with a better-aligned window.

Our recovery rates should therefore be interpreted as a lower bound. They characterize keys whose biased signatures form a dense, contiguous, and sufficiently aligned run within a sampled window. A signer whose bias is intermittent may thus be vulnerable in a way our measurement does not detect.

\paragraph{Dataset Limitation}

Due to resource constraints, we restricted our Solana signature collection to \solanaepochs{} epochs, already yielding \solanasignatures{}. By design, this makes our Solana findings a lower bound; for example, we miss cross-key reuse outside the sampled epochs.

\paragraph{Assumption of Minimum Bias Size}

Recent work~\cite{EC:AlbHen21,EPRINT:GWHH24} has shown substantial progress in lattice-based attacks, enabling key recovery from very small biases and few signatures. However, these techniques are computationally expensive and therefore impractical for large-scale analysis of billions of signatures. We therefore analyze only larger biases.

\section{Conclusion}

In this work, we show that key-dependent nonce generation, as used in Bitcoin BIP340 (Taproot) and \gls{EdDSA} signatures, regularly does not survive contact with reality, as showcased by two classes of failures we observe. First, we find \bitcoinschnorrbrokenkeyshnp{} recoverable BIP340 keys producing fixed-bit biases in their nonces, found only by searching down to 6 fixed bits, with \bitcoinschnorrbrokenkeyswindow{} of them visible only to a stepping window search. Second, we find operator-side batch signing that reuses a single nonce across keys instead of per-key nonces, most prominently in Ed25519 on Solana and Cardano. Such cross-key nonce reuse appears wherever one operator signs for many keys in a single operation---Solana fee payers, Cardano consolidations, and managed-DNSSEC providers alike---independent of the signature scheme. In contrast, for \gls{TLS} and \gls{SSH}, the issues are less common, and we recover only a handful of keys from \calc[round-mode=places,round-precision=1]{(\tlstotalsigs+\sshtotalsigs)/1e6}~million signatures.

{\newcommand{\schnorrfundsusd}{6,463,175}
The described issues let us recover \totalrecovered{} private keys, most of which are empty one-off Cardano keys. These recoverable keys endanger $\approx$\calc[round-mode=places,round-precision=1]{\totalfundsusd{}/1e6}~million USD, \calc[round-mode=places,round-precision=0]{100*\schnorrfundsusd/\totalfundsusd}\% of it in wallets whose keys we recovered from BIP340 signatures. Moreover, beyond the directly recoverable funds, \solanaresidualfunds{}~SOL and \cardanofundsunrecovered{}~ADA sit in keys that are one shared nonce short of being recoverable, with \solanaliveresidualkeys{} affected Solana keys still signing, without yet closing a cycle. Notably, we see evidence that this flaw has been exploited in Solana as recently as June 2026, indicating attackers are monitoring for this issue.
}

Overall, we show that what previous work~\cite{FC:BreHen19} observed for \gls{ECDSA} persists, as shown by \ecdsarecovered{} recovered \gls{ECDSA} keys; for example, we re-detect the same fixed nonce suffix they reported, on servers still advertising OpenSSH 7.8. However, surprisingly, it is even worse today, with many findings in Bitcoin after the publication of Breitner and Heninger's work, and critically, it even extends to schemes using key-dependent nonce generation. The pseudonymity of cryptocurrencies makes this more critical, since there is no well-established way to responsibly disclose issues to wallet owners---and even where an owner is identifiable, as with the affected DNSSEC, SSH, and TLS operators, our disclosure attempts went unanswered or were dismissed. We find it worrying that many cryptocurrency users entrust their funds to implementations that do not appear to be well audited. The problem is exacerbated by the fact that affected owners and operators have little way to detect these problems themselves except through audits of the software used, since the signature alone does not indicate whether the nonce was generated as specified.

\section*{Acknowledgments}
This research work was supported by the National Research Center for Applied Cybersecurity ATHENE and by the Dieter Schwarz Foundation.
\section*{Generative AI Usage}

We used generative AI tools, specifically ChatGPT and Claude, to assist with editorial revisions, draft initial formulations, and discuss the presentation and organization of ideas. In addition, parts of the paper's artifacts were developed with the assistance of Claude Code. We independently verified the correctness of AI-assisted artifact development by checking the relevant cryptographic properties of the produced results, including the validity of ECDSA private keys recovered from biased nonces. All scientific claims, analyses, and conclusions were reviewed and validated by the authors.

\section*{Ethical Considerations}
\phantomsection
\label{sec:ethics}

First, we present our ethical considerations based on the expected impact and the potential harms of our research and its publication for potential stakeholders. Second, we describe the mitigations we have implemented to reduce these harms and the harms that remain unmitigated. Finally, we discuss our decision to both do and publish this work.

\paragraph{Stakeholder Identification}

We identify the following broad stakeholder groups: (1) owners of cryptographic keys appearing in our analysis, including those whose signing keys may be affected; (2) server, domain, and service administrators and providers impacted by our signature collection and scanning activities; (3) users who rely on the security of the analyzed signature schemes, including users of \gls{TLS}, \gls{SSH}, \gls{DNSSEC}, and cryptocurrencies; (4) the academic research community; and (5) society at large, which may be indirectly affected by both improved cryptographic security and potential misuse of the results.

\paragraph{Ethical Principles}

\textit{Beneficence---Benefits:} By identifying weak nonces and enabling affected parties (1) to rotate vulnerable keys, our work improves the security of the analyzed systems. This directly benefits key owners by reducing the risk of key compromise and impersonation and indirectly benefits users (3) who rely on the authenticity and integrity of signatures for secure communication and cryptocurrency transactions. In addition, releasing our tooling and optimized parameters supports future research and defensive testing (4), thereby contributing to broader improvements in cryptographic practice that benefit society at large (5).

\textit{Beneficence---Harms:} As we see it, the major risk in the publication of this work lies in the possibility that malicious actors reproduce our experiments to compromise private key material of key holders (1). This would directly and financially affect crypto wallet owners, whose funds could be stolen. However, other key holders may also experience additional intangible effects, e.g., impersonation. This could also adversely affect other users (directly or indirectly) who rely on the security of the analyzed schemes (2), potentially by enabling attacks such as meddler-in-the-middle scenarios. Moreover, our signature collection methods could impose undue load on crawled services, servers, and networks, potentially adversely affecting service providers and administrators (2) and society in general (5), especially users of the crawled service (3) and downstream networks.

\textit{Respect for Persons:} Generally, participation in research should be voluntary. However, given the nature of signature collection, comprehensive opt-out procedures for our collection methodology are not always feasible. This affects the key holders (1) and the administrators and service providers included in our scans (2), since we scan and crawl all available signatures and services. While we focus our manual analysis on signatures containing weak nonces, we refrain from calling out mistakes by individual key owners to respect their privacy.

\textit{Justice:} All collected signatures are treated equally. However, our dataset is naturally restricted to publicly accessible signatures.

\textit{Respect for Law and Public Interest:} While we were able to recover the private keys to cryptocurrency wallets, we refrained from performing any operation with these keys. Most importantly, we do not perform any transactions using these wallets or sign anything with recovered keys.

\paragraph{Mitigations and Unmitigated Harms}

We implement several measures to prevent malicious actors from misusing our research. Naturally, we refrain from publishing any private keys, non-trivial nonces, or specific information on which keys are affected by our attacks. Access to this information is restricted to the research team, and appropriate technical controls ensure this. Moreover, we take measures to inform affected parties of the issues we found. We describe the related disclosure processes in \cref{sec:disclosure} and assume that affected key owners will have sufficient time and incentive to implement measures. Nevertheless, the risk remains that malicious actors reproduce our experiments after publication but before key owners rotate their keys. This is especially the case for wallet owners we were unable to identify due to the inherent pseudonymity of cryptocurrencies.

We adhered to standard best practices as outlined in~\cite{USENIX:DurWusHal13} when conducting Internet scans and signature collection. We host a website on the IP addresses used for scanning and signature collection. This website includes information on scans performed and allows server operators and network providers to opt out of our scans. We also monitor the abuse contact for the networks on which the scanning machines operate and honor any requests to stop scanning specific networks or servers. This measure partially mitigates the issues related to informed consent. Additionally, we perform scans in a randomized order and with bandwidth constraints to prevent overloading services and networks. For our DNSSEC signature collection, we used OpenINTEL's active forward-DNS measurement~\cite{van_rijswijk-deij_high-performance_2016} instead of scanning DNS servers to reduce load on networks. For TLS and SSH, however, existing and available datasets proved insufficient for our purposes.

\paragraph{Decision to Publish}

Publishing this work entails a residual risk that attackers could reproduce our techniques to compromise vulnerable keys before all affected parties rotate them. However, the underlying attacks are well known, and our disclosure enables key holders to mitigate these risks. Moreover, prior work shows that some of these issues are already exploited in the wild~\cite{FC:JacDon26}, and we see evidence that similar exploitation has happened for Solana wallets. We conclude that the security benefits of disclosure---improving key hygiene and reducing long-term exposure---outweigh the remaining risks and therefore justify publication.

\bibliographystyle{IEEEtran}
\bibliography{bib/abbrev2, bib/crypto, bib/rfc, bib/references}

\begin{thebibliography}{10}
\providecommand{\url}[1]{#1}
\csname url@samestyle\endcsname
\providecommand{\newblock}{\relax}
\providecommand{\bibinfo}[2]{#2}
\providecommand{\BIBentrySTDinterwordspacing}{\spaceskip=0pt\relax}
\providecommand{\BIBentryALTinterwordstretchfactor}{4}
\providecommand{\BIBentryALTinterwordspacing}{\spaceskip=\fontdimen2\font plus
\BIBentryALTinterwordstretchfactor\fontdimen3\font minus \fontdimen4\font\relax}
\providecommand{\BIBforeignlanguage}[2]{{%
\expandafter\ifx\csname l@#1\endcsname\relax
\typeout{** WARNING: IEEEtran.bst: No hyphenation pattern has been}%
\typeout{** loaded for the language `#1'. Using the pattern for}%
\typeout{** the default language instead.}%
\else
\language=\csname l@#1\endcsname
\fi
#2}}
\providecommand{\BIBdecl}{\relax}
\BIBdecl

\bibitem{RAID:BreRos18}
M.~Brengel and C.~Rossow, ``Identifying key leakage of bitcoin users,'' in \emph{Research in Attacks, Intrusions, and Defenses}, M.~Bailey, T.~Holz, M.~Stamatogiannakis, and S.~Ioannidis, Eds.\hskip 1em plus 0.5em minus 0.4em\relax Cham: Springer International Publishing, 2018, pp. 623--643.

\bibitem{FC:BreHen19}
J.~Breitner and N.~Heninger, ``Biased nonce sense: Lattice attacks against weak {ECDSA} signatures in cryptocurrencies,'' in \emph{FC 2019}, ser. {LNCS}, I.~Goldberg and T.~Moore, Eds., vol. 11598.\hskip 1em plus 0.5em minus 0.4em\relax Frigate Bay, St. Kitts and Nevis: Springer, Cham, Switzerland, Feb.~18--22, 2019, pp. 3--20.

\bibitem{FC:JacDon26}
V.~Jacquot and B.~Donnet, ``Short paper: Oops. . . i did it again. i reused my nonce.'' in \emph{FC 2026}, Mar. 2026.

\bibitem{bip0340}
W.~Pieter, J.~Nick, and J.~Nick, ``{BIP} 0340: Schnorr signatures for secp256k1,'' \url{https://github.com/bitcoin/bips/blob/master/bip-0340.mediawiki}, 2020, accessed: 2026-02-05.

\bibitem{cardano-blogpost}
\BIBentryALTinterwordspacing
{Beosin}, ``Ed25519 implementation flaw in secondfi wallet leads to private key compromise.'' [Online]. Available: \url{https://beosin.com/resources/ed25519-implementation-flaw-in-secondfi-wallet-leads-to-private-key-compromise}
\BIBentrySTDinterwordspacing

\bibitem{C:ElGamal84}
T.~{ElGamal}, ``A public key cryptosystem and a signature scheme based on discrete logarithms,'' in \emph{CRYPTO'84}, ser. {LNCS}, G.~R. Blakley and D.~Chaum, Eds., vol. 196.\hskip 1em plus 0.5em minus 0.4em\relax Santa Barbara, CA, USA: Springer Berlin Heidelberg, Germany, Aug.~19--23, 1984, pp. 10--18.

\bibitem{JC:Schnorr91}
C.-P. Schnorr, ``Efficient signature generation by smart cards,'' \emph{Journal of Cryptology}, vol.~4, no.~3, pp. 161--174, Jan. 1991.

\bibitem{FIPS1402}
N.~I. of~Standards and Technology, ``{Digital Signature Standard (DSS)},'' U.S. Department of Commerce, Washington, D.C., Tech. Rep. Federal Information Processing Standards Publications (FIPS) 186-5, February 03, 2023, 2023.

\bibitem{rfc8032}
\BIBentryALTinterwordspacing
S.~Josefsson and I.~Liusvaara, ``{Edwards-Curve Digital Signature Algorithm (EdDSA)},'' RFC 8032, Jan. 2017. [Online]. Available: \url{https://www.rfc-editor.org/info/rfc8032/}
\BIBentrySTDinterwordspacing

\bibitem{rfc6979}
\BIBentryALTinterwordspacing
T.~Pornin, ``{Deterministic Usage of the Digital Signature Algorithm (DSA) and Elliptic Curve Digital Signature Algorithm (ECDSA)},'' RFC 6979, Aug. 2013. [Online]. Available: \url{https://www.rfc-editor.org/info/rfc6979}
\BIBentrySTDinterwordspacing

\bibitem{C:BonVen96}
D.~Boneh and R.~Venkatesan, ``Hardness of computing the most significant bits of secret keys in {Diffie}-{Hellman} and related schemes,'' in \emph{CRYPTO'96}, ser. {LNCS}, N.~Koblitz, Ed., vol. 1109.\hskip 1em plus 0.5em minus 0.4em\relax Santa Barbara, CA, USA: Springer Berlin Heidelberg, Germany, Aug.~18--22, 1996, pp. 129--142.

\bibitem{Nguyen2001}
P.~Q. Nguyen, ``The dark side of the hidden number problem: Lattice attacks on {DSA},'' in \emph{Cryptography and Computational Number Theory}, K.-Y. Lam, I.~Shparlinski, H.~Wang, and C.~Xing, Eds.\hskip 1em plus 0.5em minus 0.4em\relax Basel: Birkh{\"a}user Basel, 2001, pp. 321--330.

\bibitem{DCC:NguShp03}
P.~Q. Nguyen and I.~E. Shparlinski, ``The insecurity of the elliptic curve digital signature algorithm with partially known nonces,'' \emph{{DCC}}, vol.~30, no.~2, pp. 201--217, 2003.

\bibitem{SAC:HlaRos06}
M.~Hlav{\'a}c and T.~Rosa, ``Extended hidden number problem and its cryptanalytic applications,'' in \emph{SAC 2006}, ser. {LNCS}, E.~Biham and A.~M. Youssef, Eds., vol. 4356.\hskip 1em plus 0.5em minus 0.4em\relax Montreal, Canada: Springer Berlin Heidelberg, Germany, Aug.~17--18, 2007, pp. 114--133.

\bibitem{CiC:DeMHen24}
G.~{De Micheli} and N.~Heninger, ``Survey: Recovering cryptographic keys from partial information, by example,'' \emph{{CiC}}, vol.~1, no.~1, p.~28, 2024.

\bibitem{C:RyaHen23}
K.~Ryan and N.~Heninger, ``Fast practical lattice reduction through iterated compression,'' in \emph{CRYPTO~2023, Part~III}, ser. {LNCS}, H.~Handschuh and A.~Lysyanskaya, Eds., vol. 14083.\hskip 1em plus 0.5em minus 0.4em\relax Santa Barbara, CA, USA: Springer, Cham, Switzerland, Aug.~20--24, 2023, pp. 3--36.

\bibitem{EC:AlbHen21}
M.~R. Albrecht and N.~Heninger, ``On bounded distance decoding with predicate: Breaking the ``lattice barrier'' for the hidden number problem,'' in \emph{EUROCRYPT~2021, Part~I}, ser. {LNCS}, A.~Canteaut and F.-X. Standaert, Eds., vol. 12696.\hskip 1em plus 0.5em minus 0.4em\relax Zagreb, Croatia: Springer, Cham, Switzerland, Oct.~17--21, 2021, pp. 528--558.

\bibitem{TCHES:SETA22}
C.~Sun, T.~Espitau, M.~Tibouchi, and M.~Abe, ``Guessing bits: Improved lattice attacks on ({EC}){DSA} with nonce leakage,'' \emph{{IACR} {TCHES}}, vol. 2022, no.~1, pp. 391--413, 2022.

\bibitem{TCHES:XDWL23}
L.~Xu, Z.~Dai, B.~Wu, and D.~Lin, ``Improved attacks on ({EC}){DSA} with nonce leakage by lattice sieving with predicate,'' \emph{{IACR} {TCHES}}, vol. 2023, no.~2, pp. 568--586, 2023.

\bibitem{AC:GWHH24}
Y.~Gao, J.~Wang, H.~Hu, and B.~He, ``Attacking {ECDSA} with nonce leakage by lattice sieving: Bridging the gap with fourier analysis-based attacks,'' in \emph{ASIACRYPT~2024, Part~VIII}, ser. {LNCS}, K.-M. Chung and Y.~Sasaki, Eds., vol. 15491.\hskip 1em plus 0.5em minus 0.4em\relax Kolkata, India: Springer, Singapore, Singapore, Dec.~9--13, 2024, pp. 3--34.

\bibitem{bip0341}
W.~Pieter, J.~Nick, and J.~Nick, ``{BIP} 0341: Taproot: Segwit version 1 spending rules,'' \url{https://github.com/bitcoin/bips/blob/master/bip-0341.mediawiki}, 2020, accessed: 2026-02-05.

\bibitem{oldfaithful}
\BIBentryALTinterwordspacing
{Triton One}, ``Project yellowstone: Old faithful.'' [Online]. Available: \url{https://old-faithful.net}
\BIBentrySTDinterwordspacing

\bibitem{RFC4253}
\BIBentryALTinterwordspacing
C.~M. Lonvick and T.~Ylonen, ``{The Secure Shell (SSH) Transport Layer Protocol},'' RFC 4253, Jan. 2006. [Online]. Available: \url{https://www.rfc-editor.org/info/rfc4253}
\BIBentrySTDinterwordspacing

\bibitem{RFC4252}
\BIBentryALTinterwordspacing
------, ``{The Secure Shell (SSH) Authentication Protocol},'' RFC 4252, Jan. 2006. [Online]. Available: \url{https://www.rfc-editor.org/info/rfc4252}
\BIBentrySTDinterwordspacing

\bibitem{RFC5656}
\BIBentryALTinterwordspacing
D.~Stebila and J.~Green, ``{Elliptic Curve Algorithm Integration in the Secure Shell Transport Layer},'' RFC 5656, Dec. 2009. [Online]. Available: \url{https://www.rfc-editor.org/info/rfc5656}
\BIBentrySTDinterwordspacing

\bibitem{USENIX:DurWusHal13}
\BIBentryALTinterwordspacing
Z.~Durumeric, E.~Wustrow, and J.~A. Halderman, ``{ZMap}: Fast internet-wide scanning and its security applications,'' in \emph{USENIX Security 2013}, S.~T. King, Ed.\hskip 1em plus 0.5em minus 0.4em\relax Washington, DC, USA: {USENIX} Association, Aug.~14--16, 2013, pp. 605--620. [Online]. Available: \url{https://www.usenix.org/conference/usenixsecurity13/technical-sessions/paper/durumeric}
\BIBentrySTDinterwordspacing

\bibitem{rfc9364}
\BIBentryALTinterwordspacing
P.~E. Hoffman, ``{DNS Security Extensions (DNSSEC)},'' RFC 9364, Feb. 2023. [Online]. Available: \url{https://www.rfc-editor.org/info/rfc9364}
\BIBentrySTDinterwordspacing

\bibitem{van_rijswijk-deij_high-performance_2016}
R.~van Rijswijk-Deij, M.~Jonker, A.~Sperotto, and A.~Pras, ``A high-performance, scalable infrastructure for large-scale active {DNS} measurements,'' \emph{IEEE Journal on Selected Areas in Communications}, vol.~34, no.~6, pp. 1877--1888, 2016.

\bibitem{xprfullhistory}
{XRP Ledger}, ``Xrp ledger - configure full history,'' \url{https://xrpl.org/docs/infrastructure/configuration/data-retention/configure-full-history}, 2026, accessed: 2026-02-05.

\bibitem{censys15}
Z.~Durumeric, D.~Adrian, A.~Mirian, M.~Bailey, and J.~A. Halderman, ``A search engine backed by {I}nternet-wide scanning,'' in \emph{22nd {ACM} Conference on Computer and Communications Security}, Oct. 2015.

\bibitem{php_gmp_init}
{PHP Documentation Group}, ``gmp\_init - manual,'' \url{https://www.php.net/manual/en/function.gmp-init.php}, 2026, accessed: 2026-02-04.

\bibitem{secondfi_incident}
\BIBentryALTinterwordspacing
{SecondFi}, ``Security incident update.'' [Online]. Available: \url{https://kb.secondfi.io/en/article/security-incident-update-dxv72a/}
\BIBentrySTDinterwordspacing

\bibitem{USENIX:HDWH12}
\BIBentryALTinterwordspacing
N.~Heninger, Z.~Durumeric, E.~Wustrow, and J.~A. Halderman, ``Mining your ps and qs: Detection of widespread weak keys in network devices,'' in \emph{USENIX Security 2012}, T.~Kohno, Ed.\hskip 1em plus 0.5em minus 0.4em\relax Bellevue, WA, USA: {USENIX} Association, Aug.~8--10, 2012, pp. 205--220. [Online]. Available: \url{https://www.usenix.org/conference/usenixsecurity12/technical-sessions/presentation/heninger}
\BIBentrySTDinterwordspacing

\bibitem{FC:BHHMNW14}
J.~W. Bos, J.~A. Halderman, N.~Heninger, J.~Moore, M.~Naehrig, and E.~Wustrow, ``Elliptic curve cryptography in practice,'' in \emph{FC 2014}, ser. {LNCS}, N.~Christin and R.~{Safavi-Naini}, Eds., vol. 8437.\hskip 1em plus 0.5em minus 0.4em\relax Christ Church, Barbados: Springer Berlin Heidelberg, Germany, Mar.~3--7, 2014, pp. 157--175.

\bibitem{EPRINT:CouEmiVal14}
\BIBentryALTinterwordspacing
N.~T. Courtois, P.~Emirdag, and F.~Valsorda, ``Private key recovery combination attacks: On extreme fragility of popular {Bitcoin} key management, wallet and cold storage solutions in presence of poor {RNG} events,'' Cryptology ePrint Archive, Report 2014/848, 2014. [Online]. Available: \url{https://eprint.iacr.org/2014/848}
\BIBentrySTDinterwordspacing

\bibitem{HITB:Val14}
\BIBentryALTinterwordspacing
F.~Valsorda, ``Exploiting {ECDSA} failures in the {Bitcoin} blockchain,'' Hack In The Box Security Conference (HITBSecConf), Kuala Lumpur, 2014, slides. [Online]. Available: \url{https://web.archive.org/web/20141127042750/http://conference.hitb.org/hitbsecconf2014kul/materials/D1T1%20-%20Filippo%20Valsorda%20-%20Exploiting%20ECDSA%20Failures%20in%20the%20Bitcoin%20Blockchain.pdf}
\BIBentrySTDinterwordspacing

\bibitem{cryptoeprint:2015/262}
\BIBentryALTinterwordspacing
H.~Böck, ``A look at the {PGP} ecosystem through the key server data,'' Cryptology {ePrint} Archive, Paper 2015/262, 2015. [Online]. Available: \url{https://eprint.iacr.org/2015/262}
\BIBentrySTDinterwordspacing

\bibitem{HOPE:CasVal16}
\BIBentryALTinterwordspacing
R.~Castellucci and F.~Valsorda, ``Stealing {Bitcoin} with math,'' The Eleventh {HOPE}, 2016. [Online]. Available: \url{https://speakerdeck.com/filosottile/stealing-bitcoin-with-math-hope-xi}
\BIBentrySTDinterwordspacing

\bibitem{AFRICACRYPT:RowBreHen23}
D.~Rowe, J.~Breitner, and N.~Heninger, ``The curious case of the half-half {Bitcoin} {ECDSA} nonces,'' in \emph{AFRICACRYPT 23}, ser. {LNCS}, N.~{El Mrabet}, L.~{De Feo}, and S.~Duquesne, Eds., vol. 14064.\hskip 1em plus 0.5em minus 0.4em\relax Sousse, Tunisia: Springer, Cham, Switzerland, Jul.~19--21, 2023, pp. 273--284.

\bibitem{EPRINT:Macchetti23}
\BIBentryALTinterwordspacing
M.~Macchetti, ``A novel related nonce attack for {ECDSA},'' Cryptology ePrint Archive, Report 2023/305, 2023. [Online]. Available: \url{https://eprint.iacr.org/2023/305}
\BIBentrySTDinterwordspacing

\bibitem{CCS:BBRSS25}
F.~B{\"a}umer, M.~Brinkmann, M.~Radoy, J.~Schwenk, and J.~Somorovsky, ``On the security of {SSH} client signatures,'' in \emph{ACM CCS 2025}, C.-Y. Huang, J.-C. Chen, S.-P. Shieh, D.~Lie, and V.~Cortier, Eds.\hskip 1em plus 0.5em minus 0.4em\relax Taipei, Taiwan: {ACM} Press, Oct.~13--17, 2025, pp. 4619--4633.

\bibitem{DCC:HowSma01}
N.~{Howgrave-Graham} and N.~P. Smart, ``Lattice attacks on digital signature schemes,'' \emph{{DCC}}, vol.~23, no.~3, pp. 283--290, 2001.

\bibitem{SAC:FauGoyRen12}
J.-C. Faug{\`e}re, C.~Goyet, and G.~Renault, ``Attacking ({EC}){DSA} given only an implicit hint,'' in \emph{SAC 2012}, ser. {LNCS}, L.~R. Knudsen and H.~Wu, Eds., vol. 7707.\hskip 1em plus 0.5em minus 0.4em\relax Windsor, Ontario, Canada: Springer Berlin Heidelberg, Germany, Aug.~15--16, 2013, pp. 252--274.

\bibitem{SAC:GouRivVer16}
D.~Goudarzi, M.~Rivain, and D.~Vergnaud, ``Lattice attacks against elliptic-curve signatures with blinded scalar multiplication,'' in \emph{SAC 2016}, ser. {LNCS}, R.~Avanzi and H.~M. Heys, Eds., vol. 10532.\hskip 1em plus 0.5em minus 0.4em\relax St. John's, NL, Canada: Springer, Cham, Switzerland, Aug.~10--12, 2016, pp. 120--139.

\bibitem{CCS:FanWanChe16}
S.~Fan, W.~Wang, and Q.~Cheng, ``Attacking {OpenSSL} implementation of {ECDSA} with a few signatures,'' in \emph{ACM CCS 2016}, E.~R. Weippl, S.~Katzenbeisser, C.~Kruegel, A.~C. Myers, and S.~Halevi, Eds.\hskip 1em plus 0.5em minus 0.4em\relax Vienna, Austria: {ACM} Press, Oct.~24--28, 2016, pp. 1505--1515.

\bibitem{AFRICACRYPT:DeMPiaPie20}
G.~{De Micheli}, R.~Piau, and C.~Pierrot, ``A tale of three signatures: Practical attack of {ECDSA} with {wNAF},'' in \emph{AFRICACRYPT 20}, ser. {LNCS}, A.~Nitaj and A.~M. Youssef, Eds., vol. 12174.\hskip 1em plus 0.5em minus 0.4em\relax Cairo, Egypt: Springer, Cham, Switzerland, Jul.~20--22, 2020, pp. 361--381.

\bibitem{INSCRYPT:LiFanLu21}
S.~Li, S.~Fan, and X.~Lu, ``Attacking ecdsa leaking discrete bits with a more efficient lattice,'' in \emph{Information Security and Cryptology}, Y.~Yu and M.~Yung, Eds.\hskip 1em plus 0.5em minus 0.4em\relax Cham: Springer International Publishing, 2021, pp. 251--266.

\bibitem{ACISP:CPCL22}
J.~Cao, Y.~Pan, Q.~Cheng, and X.~Li, ``Handle the traces: Revisiting the attack on {ECDSA} with {EHNP},'' in \emph{ACISP 22}, ser. {LNCS}, K.~Nguyen, G.~Yang, F.~Guo, and W.~Susilo, Eds., vol. 13494.\hskip 1em plus 0.5em minus 0.4em\relax Wollongong, NSW, Australia: Springer, Cham, Switzerland, Nov.~28--30, 2022, pp. 147--167.

\bibitem{ACISP:TanFan25}
T.~Tang and S.~Fan, ``Lattice attack with {EHNP}: Key recovery from two {ECDSA} signatures and breaking the information-theoretic limit,'' in \emph{ACISP 25, Part~I}, ser. {LNCS}, W.~Susilo and J.~Pieprzyk, Eds., vol. 15658.\hskip 1em plus 0.5em minus 0.4em\relax Wollongong, NSW, Australia: Springer, Singapore, Singapore, Jul.~14--16, 2025, pp. 245--266.

\bibitem{C:Kocher96}
P.~C. Kocher, ``Timing attacks on implementations of {Diffie}-{Hellman}, {RSA}, {DSS}, and other systems,'' in \emph{CRYPTO'96}, ser. {LNCS}, N.~Koblitz, Ed., vol. 1109.\hskip 1em plus 0.5em minus 0.4em\relax Santa Barbara, CA, USA: Springer Berlin Heidelberg, Germany, Aug.~18--22, 1996, pp. 104--113.

\bibitem{ESORICS:BruTuv11}
B.~B. Brumley and N.~Tuveri, ``Remote timing attacks are still practical,'' in \emph{ESORICS~2011}, ser. {LNCS}, V.~Atluri and C.~D\'{\i}az, Eds., vol. 6879.\hskip 1em plus 0.5em minus 0.4em\relax Leuven, Belgium: Springer Berlin Heidelberg, Germany, Sep.~12--14, 2011, pp. 355--371.

\bibitem{TCHES:JSSS20}
\BIBentryALTinterwordspacing
J.~Jancar, V.~Sedlacek, P.~Svenda, and M.~Sys, ``Minerva: The curse of {ECDSA} nonces,'' \emph{{IACR} {TCHES}}, vol. 2020, no.~4, pp. 281--308, 2020. [Online]. Available: \url{https://tches.iacr.org/index.php/TCHES/article/view/8684}
\BIBentrySTDinterwordspacing

\bibitem{SP:ABHGT19}
A.~C. Aldaya, B.~B. Brumley, S.~ul~Hassan, C.~P. Garc{\'i}a, and N.~Tuveri, ``Port contention for fun and profit,'' in \emph{2019 {IEEE} Symposium on Security and Privacy}.\hskip 1em plus 0.5em minus 0.4em\relax San Francisco, CA, USA: {IEEE} Computer Society Press, May~19--23, 2019, pp. 870--887.

\bibitem{USENIX:MSEH20}
\BIBentryALTinterwordspacing
D.~Moghimi, B.~Sunar, T.~Eisenbarth, and N.~Heninger, ``{TPM}-{FAIL}: {TPM} meets timing and lattice attacks,'' in \emph{USENIX Security 2020}, S.~Capkun and F.~Roesner, Eds.\hskip 1em plus 0.5em minus 0.4em\relax {USENIX} Association, Aug.~12--14, 2020, pp. 2057--2073. [Online]. Available: \url{https://www.usenix.org/conference/usenixsecurity20/presentation/moghimi-tpm}
\BIBentrySTDinterwordspacing

\bibitem{AC:BruHak09}
B.~B. Brumley and R.~M. Hakala, ``Cache-timing template attacks,'' in \emph{ASIACRYPT~2009}, ser. {LNCS}, M.~Matsui, Ed., vol. 5912.\hskip 1em plus 0.5em minus 0.4em\relax Tokyo, Japan: Springer Berlin Heidelberg, Germany, Dec.~6--10, 2009, pp. 667--684.

\bibitem{CHES:BPSY14}
N.~Benger, J.~van~de Pol, N.~P. Smart, and Y.~Yarom, ````ooh aah... just a little bit'': A small amount of side channel can go a long way,'' in \emph{CHES~2014}, ser. {LNCS}, L.~Batina and M.~Robshaw, Eds., vol. 8731.\hskip 1em plus 0.5em minus 0.4em\relax Busan, South Korea: Springer Berlin Heidelberg, Germany, Sep.~23--26, 2014, pp. 75--92.

\bibitem{RSA:vdPSmaYar15}
J.~van~de Pol, N.~P. Smart, and Y.~Yarom, ``Just a little bit more,'' in \emph{CT-RSA~2015}, ser. {LNCS}, K.~Nyberg, Ed., vol. 9048.\hskip 1em plus 0.5em minus 0.4em\relax San Francisco, CA, USA: Springer, Cham, Switzerland, Apr.~20--24, 2015, pp. 3--21.

\bibitem{TCHES:DDEGHM18}
\BIBentryALTinterwordspacing
F.~Dall, G.~{De Micheli}, T.~Eisenbarth, D.~Genkin, N.~Heninger, A.~Moghimi, and Y.~Yarom, ``{CacheQuote}: Efficiently recovering long-term secrets of {SGX} {EPID} via cache attacks,'' \emph{{IACR} {TCHES}}, vol. 2018, no.~2, pp. 171--191, 2018. [Online]. Available: \url{https://tches.iacr.org/index.php/TCHES/article/view/879}
\BIBentrySTDinterwordspacing

\bibitem{TCHES:Ryan18}
\BIBentryALTinterwordspacing
K.~Ryan, ``Return of the hidden number problem,'' \emph{{IACR} {TCHES}}, vol. 2019, no.~1, pp. 146--168, 2018. [Online]. Available: \url{https://tches.iacr.org/index.php/TCHES/article/view/7337}
\BIBentrySTDinterwordspacing

\bibitem{CCS:Ryan19}
------, ``Hardware-backed heist: Extracting {ECDSA} keys from qualcomm's {TrustZone},'' in \emph{ACM CCS 2019}, L.~Cavallaro, J.~Kinder, X.~Wang, and J.~Katz, Eds.\hskip 1em plus 0.5em minus 0.4em\relax London, UK: {ACM} Press, Nov.~11--15, 2019, pp. 181--194.

\bibitem{USENIX:WSBS20}
\BIBentryALTinterwordspacing
S.~Weiser, D.~Schrammel, L.~Bodner, and R.~Spreitzer, ``Big numbers - big troubles: Systematically analyzing nonce leakage in ({EC}){DSA} implementations,'' in \emph{USENIX Security 2020}, S.~Capkun and F.~Roesner, Eds.\hskip 1em plus 0.5em minus 0.4em\relax {USENIX} Association, Aug.~12--14, 2020, pp. 1767--1784. [Online]. Available: \url{https://www.usenix.org/conference/usenixsecurity20/presentation/weiser}
\BIBentrySTDinterwordspacing

\bibitem{USENIX:GHTGAB20}
\BIBentryALTinterwordspacing
C.~P. Garc{\'i}a, S.~ul~Hassan, N.~Tuveri, I.~Gridin, A.~C. Aldaya, and B.~B. Brumley, ``Certified side channels,'' in \emph{USENIX Security 2020}, S.~Capkun and F.~Roesner, Eds.\hskip 1em plus 0.5em minus 0.4em\relax {USENIX} Association, Aug.~12--14, 2020, pp. 2021--2038. [Online]. Available: \url{https://www.usenix.org/conference/usenixsecurity20/presentation/garcia}
\BIBentrySTDinterwordspacing

\bibitem{AC:AFGKTZ14}
D.~F. Aranha, P.-A. Fouque, B.~G{\'e}rard, J.-G. Kammerer, M.~Tibouchi, and J.-C. Zapalowicz, ``{GLV}/{GLS} decomposition, power analysis, and attacks on {ECDSA} signatures with single-bit nonce bias,'' in \emph{ASIACRYPT~2014, Part~I}, ser. {LNCS}, P.~Sarkar and T.~Iwata, Eds., vol. 8873.\hskip 1em plus 0.5em minus 0.4em\relax Kaoshiung, Taiwan, R.O.C.: Springer Berlin Heidelberg, Germany, Dec.~7--11, 2014, pp. 262--281.

\bibitem{CCS:GPPTY16}
D.~Genkin, L.~Pachmanov, I.~Pipman, E.~Tromer, and Y.~Yarom, ``{ECDSA} key extraction from mobile devices via nonintrusive physical side channels,'' in \emph{ACM CCS 2016}, E.~R. Weippl, S.~Katzenbeisser, C.~Kruegel, A.~C. Myers, and S.~Halevi, Eds.\hskip 1em plus 0.5em minus 0.4em\relax Vienna, Austria: {ACM} Press, Oct.~24--28, 2016, pp. 1626--1638.

\bibitem{RSA:BFMT16}
P.~Belgarric, P.-A. Fouque, G.~{Macario-Rat}, and M.~Tibouchi, ``Side-channel analysis of {Weierstrass} and {Koblitz} curve {ECDSA} on android smartphones,'' in \emph{CT-RSA~2016}, ser. {LNCS}, K.~Sako, Ed., vol. 9610.\hskip 1em plus 0.5em minus 0.4em\relax San Francisco, CA, USA: Springer, Cham, Switzerland, Feb.~29~--~Mar.~4, 2016, pp. 236--252.

\bibitem{EUROSP:AYWSZGYP21}
M.~Alam, B.~B. Yilmaz, F.~Werner, N.~Samwel, A.~G. Zajic, D.~Genkin, Y.~Yarom, and M.~Prvulovic, ``Nonce@once: {A} single-trace {EM} side channel attack on several constant-time elliptic curve implementations in mobile platforms,'' in \emph{2021 {IEEE} European Symposium on Security and Privacy}.\hskip 1em plus 0.5em minus 0.4em\relax Vienna, Austria: {IEEE} Computer Society Press, Sep.~6--10, 2021, pp. 507--522.

\bibitem{CHES:BDLSY11}
D.~J. Bernstein, N.~Duif, T.~Lange, P.~Schwabe, and B.-Y. Yang, ``High-speed high-security signatures,'' in \emph{CHES~2011}, ser. {LNCS}, B.~Preneel and T.~Takagi, Eds., vol. 6917.\hskip 1em plus 0.5em minus 0.4em\relax Nara, Japan: Springer Berlin Heidelberg, Germany, Sep.~28~--~Oct.~1, 2011, pp. 124--142.

\bibitem{CVE-2024-31497}
F.~Bäumer and M.~Brinkmann, ``{CVE}-2024-31497,'' Available from MITRE, {CVE-ID} {CVE}-2024-31497, \url{https://cve.mitre.org/cgi-bin/cvename.cgi?name=cve-2024-31497}, Apr. 2024, accessed: 2026-02-04.

\bibitem{EPRINT:GWHH24}
\BIBentryALTinterwordspacing
Y.~Gao, J.~Wang, H.~Hu, and B.~He, ``Attacking {ECDSA} with nonce leakage by lattice sieving: Bridging the gap with fourier analysis-based attacks,'' Cryptology {ePrint} Archive, Report 2024/296, 2024. [Online]. Available: \url{https://eprint.iacr.org/2024/296}
\BIBentrySTDinterwordspacing

\bibitem{C:DDGR20}
D.~{Dachman-Soled}, L.~Ducas, H.~Gong, and M.~Rossi, ``{LWE} with side information: Attacks and concrete security estimation,'' in \emph{CRYPTO~2020, Part~II}, ser. {LNCS}, D.~Micciancio and T.~Ristenpart, Eds., vol. 12171.\hskip 1em plus 0.5em minus 0.4em\relax Santa Barbara, CA, USA: Springer, Cham, Switzerland, Aug.~17--21, 2020, pp. 329--358.

\end{thebibliography}

\cleardoublepage
\appendices
\crefalias{section}{appendix}
\crefalias{subsection}{appendix}
\section{Open Science}

As part of this paper, we release the tooling used for our large-scale lattice-based analysis of \gls{ECDSA} signatures. For signature collection, we provide the crawling and scanning scripts used to gather signatures. For signature analysis, we provide our analysis framework, including the orchestrating architecture, the detection of single-signature and nonce-reuse vulnerabilities, as well as the \gls{HNP} solver, which detects potential nonce biases and recovers private keys. Finally, for nonce analysis, we provide the tooling used to analyze and characterize recovered nonces.

For ethical reasons, we do not release the collected signatures, as the dataset may contain sensitive or personal data, and redistributing it could have legal implications. We also withhold affected cryptographic keys, signatures, and any identifying information, such as cryptocurrency wallet addresses. This prevents malicious actors from using the released artifacts to withdraw funds, impersonate key holders, or otherwise exploit affected keys. We discuss this decision further in our ethical considerations section.

In case of acceptance, we plan to participate in the artifact evaluation to further improve the quality of our artifacts. We will provide test vectors for the released scripts to demonstrate their usage and functionality and make all artifacts available under an open-source license.

\section{Solving the HNP and EHNP with Lattices}
\label{app:hnp}

\subsection{Solving the HNP}
\label{sec:cryptanalysis:hnp:solving-hnp}

Boneh and Venkatesan~\cite{C:BonVen96} reformulate the modular \gls{HNP} equations as integer equations $a_i + k_i = t_i \cdot \alpha + b_i\cdot n$, where $b_i \in \mathbb{Z}$. Together with Kannan’s embedding, we can turn the \gls{HNP} into an instance of the \gls{uSVP}, which can be solved efficiently using available software. Consider the lattice $\Lambda(\mathbf{B})$ generated by the rows of
\begin{equation*}
\mathbf{B} = 
\begin{bmatrix}
n & & & & &\\
 & n & & &&\\
 & & \ddots & &  & \\
 & & & n & &\\
t_0 & t_1 & \dots & t_{m-1} & B/n \\
a_0 & a_1 & \dots & a_{m-1} & 0 & \tau 
\end{bmatrix}.
\end{equation*}
The variable $\tau$, known as the \textit{embedding factor}, is commonly chosen as $\tau = B$. Using the coefficient vector $\mathbf{x} = (b_0,\, \dots,\, b_{m-1},\, \alpha,\, -1)$, we get the lattice point
\begin{align*}
    \mathbf{xB} =\ &\left(b_0n + t_0\alpha - a_0, \dots, b_{m-1}n + t_{m-1}\alpha - a_{m-1}, \alpha \tfrac{B}{n}, -B\right) \\
    =\ &\left(k_0,\, \dots,\, k_{m-1},\, \alpha \tfrac{B}{n},\, -B\right).
\end{align*}
By lattice basis reduction, a \gls{uSVP} algorithm can expect to find $\mathbf{xB}$ or $\mathbf{-xB}$ with length $\norm{\mathbf{xB}} < \sqrt{m+2} \cdot B$ as the first vector of a reduced basis for $\Lambda$, if $B$ is small enough.

\paragraph{Eliminating $\alpha$ and Centering}

The runtime of \gls{uSVP} solvers depends on the lattice dimension, which can be reduced by one by eliminating $\alpha$ in the lattice~\cite{EC:AlbHen21}. This also removes the spurious short vector $(0,\, \dots,\, 0,\, B,\, 0)$, generated by $(-t_0,\, \dots,\, -t_{m-1},\, n,\, 0)$, which is often shorter than the solution vector. After solving the first equation for $\alpha$ in terms of $k_0$, we can substitute $\alpha$ in the other $m-1$ equations, and rearrange them into a new instance of the \gls{HNP}, where that vector is no longer in the lattice, and the new hidden number is $k_0$.

Another widely used~\cite{DCC:NguShp03, FC:BreHen19, EC:AlbHen21, TCHES:SETA22} improvement is to center the $k_i$ at zero by adding $w = B/2$ to each $a_i$ and defining $k_i' = k_i - w$, which is half the size of $k_i$ on average if $k_i$ is uniform. However, this is only an improvement if all $k_i > 0$. For some of our bias types, the $k_i$ are already centered (e.g., after taking the differences of signatures in a common bias setting).

\paragraph{Optimal Embedding Factor} 

After centering, the embedding factor is commonly set to $B/2$, the upper limit for~$|k_i|$. However, this choice is not optimal. Dachman-Soled et al. point out that the optimal embedding factor is the standard deviation of the distribution of the components of the solution vector~\cite[Remark~17]{C:DDGR20}. Here, assuming a uniform distribution of $k_i$, the optimal embedding factor is $\tau = B/(2\sqrt{3})$, which maximizes the gap between the expected length of the solution vector and the Gaussian heuristic described below.

\paragraph{Expected Success}

After these improvements, the volume of the lattice is $\mathrm{vol}(\Lambda) = n^{m-1}\cdot\tau$ and the expected norm squared~\cite{EC:AlbHen21} of the solution vector $\mathbf{v}$ is 
\begin{equation*}
    \mathbb{E}\left[\|\mathbf{v}\|^2\right] = ((m+1)/12)\cdot B^2.
\end{equation*}
We can expect that $\mathbf{v}$ is the shortest vector (up to sign) in the lattice if its norm is smaller than the Gaussian heuristic $\mathrm{gh}(\Lambda)$ for the length of a shortest vector in the lattice $\Lambda$, i.e., if
\begin{equation*}
    \mathbb{E}\left[\|\mathbf{v}\|\right] < \mathrm{gh}(\Lambda) \approx \sqrt{\frac{m+1}{2\pi e}}\cdot (n^{m-1}\cdot \tau)^{1/(m+1)}.
\end{equation*}
In our setting, $B$ is predetermined by the bias of the nonces, so $m$ has to be increased until this condition is satisfied. In practice, the output of an \gls{uSVP} solver does not achieve the Gaussian heuristic, but is given  by $\delta^{m+1}\cdot \mathrm{vol}(\Lambda)^{1/(m+1)}$, where $\delta$ is the \emph{approximation factor} of the solver. We expect an algorithm to solve the \gls{HNP} if the output length is less than $\mathrm{gh}(\Lambda)$. Empirically, LLL and \flatter~\cite{C:RyaHen23} achieve $\delta \approx 1.02$, while the approximation factor for BKZ depends on the block size, with $\delta \approx 1.01$ being feasible in practice.

\subsection{Solving the HNP-2H}

The HNP-2H can also be reduced to an instance of the \gls{uSVP} and solved with lattice reduction. As before, we rewrite the modular equations as integer equations $a_i + 2^\rho k^H_i + k^L_i = t_i \cdot \alpha + b_i \cdot n$ with $b_i \in \mathbb{Z}$. The two holes are scaled against each other so that both contribute components of the same size $C = B_H B_L$ to the solution vector.

Consider the lattice $\Lambda(\mathbf{B})$ generated by the rows of
\begin{equation*}
\mathbf{B} =
\begin{bmatrix}
nB_H \cdot \mathbf{I}_m & \mathbf{0} & 0 & 0 \\
-2^\rho B_H \cdot \mathbf{I}_m & B_L \cdot \mathbf{I}_m & 0 & 0 \\
(t_i B_H)^{m-1}_{i=0} & \mathbf{0} & \tau/n & 0 \\
(a_i B_H)^{m-1}_{i=0} & \mathbf{0} & 0 & \tau \\
\end{bmatrix},
\end{equation*}
where $\mathbf{I}_m$ is the $m \times m$-dimensional identity matrix and $\mathbf{0}$ is an
appropriately sized zero block. Using the coefficient vector
$\mathbf{x} = (b_0, \dots, b_{m-1}, k^H_0, \dots, k^H_{m-1}, \alpha, -1)$, we get the lattice point
\begin{equation*}
\mathbf{xB} = (B_Hk^L_0, \dots, B_Hk^L_{m-1},\, B_Lk^H_0, \dots, B_Lk^H_{m-1},\, \alpha \tau/n,\, -\tau),
\end{equation*}
whose first $2m$ components are bounded by $C$.

\paragraph{Eliminating $\alpha$}

As in the \gls{HNP} case, $\Lambda(\mathbf{B})$ contains the spurious vector $(0, \dots, 0, \tau, 0)$, generated by $(-t_0, \dots, -t_{m-1}, 0, \dots, 0, n, 0)$. Here it is not merely \emph{often} shorter than the solution vector but \emph{always}: $\mathbf{xB}$ has $-\tau$ as its last component, so $\norm{\mathbf{xB}} > \tau$ holds unconditionally and $\mathbf{xB}$ is never the shortest vector of $\Lambda(\mathbf{B})$.

Eliminating $\alpha$ yields a basis $B'$ with dimension $2m+1$. Setting the embedding factor $\tau = C = B_HB_L$, we end up with a target vector with expected length $||\mathbf{xB'}|| < \sqrt{2m + 1}B_HB_L$ as the first vector of a reduced basis for $\Lambda(B')$. Thus, compared to HNP, the lattice dimension is almost doubled.

\end{document}